\documentclass[11pt]{article}
\PassOptionsToPackage{pdfversion=1.6}{hyperref}
\usepackage[preprint]{acl}
\usepackage{times}
\usepackage{latexsym}
\usepackage[T1]{fontenc}
\usepackage{microtype,graphicx}
\usepackage{xcolor}
\usepackage{booktabs,multirow,array}
\usepackage{amsmath,amssymb,amsthm,mathtools}
\usepackage{algorithm,algorithmic}
\DeclareCaptionJustification{aclleft}{\rightskip=0pt plus 1em\relax}
\newtheorem{theorem}{Theorem}
\newtheorem{proposition}[theorem]{Proposition}

\DeclareMathOperator*{\argmax}{arg\,max}
\DeclareMathOperator*{\argmin}{arg\,min}
\newcommand{\method}{PathMark}
\title{PathMark: Structured Encoding and Two-Stage List Decoding\\ for Multi-Bit LLM Watermarking}
\author{
  Yupeng Qiu\textsuperscript{1}\qquad
  Han Fang\textsuperscript{2}\qquad
  Ee-Chien Chang\textsuperscript{1}\\[3pt]
  \normalsize\textsuperscript{1}School of Computing, National University of Singapore, Singapore\\
  \normalsize\textsuperscript{2}School of Cyber Science and Technology,\\
  \normalsize University of Science and Technology of China, Hefei, Anhui, China
}
\hypersetup{allcolors=black,pdftitle={PathMark: Structured Encoding and Two-Stage List Decoding for Multi-Bit LLM Watermarking},pdfauthor={Yupeng Qiu, Han Fang, Ee-Chien Chang}}
\begin{document}
\maketitle
\raggedbottom
\frenchspacing

\begin{abstract}
Multi-bit watermarking enables source tracing of large language model (LLM) outputs. However, even a single bit error can lead to incorrect attribution. Reliable source tracing therefore requires accurate recovery of the complete message. Some existing methods incur exponential decoding complexity, while others struggle to recover complete messages despite high bit accuracy. This problem worsens under text editing, as these methods directly aggregate surviving watermark signals with noise. To address these challenges, we propose PathMark, a multi-bit watermarking framework that combines structured encoding with two-stage list decoding. During encoding, it maps overlapping groups of message bits to successive transitions along a finite-state path, enabling cross-bit signal sharing. During decoding, PathMark first exploits this structure to efficiently shortlist complete candidate messages from noisy aggregated observations, avoiding exhaustive search. It then reranks each candidate using a pair-level objective that measures how reliably adjacent token pairs support it, limiting the influence of editing noise. Theoretically, we prove that PathMark preserves the original LLM sequence distribution. Empirically, it improves the complete message recovery rate after paraphrasing by 37.20 percentage points over the strongest of 16 baselines.
\end{abstract}

\section{Introduction}
\label{sec:intro}
As large language models (LLMs) generate text at scale, source tracing is essential for provenance and misuse attribution. Unlike single-bit schemes that only detect whether text is watermarked \citep{kirchenbauer2023watermark,kuditipudi2024distortionfree,dathathri2024scalable}, multi-bit watermarking embeds a secret message (e.g., a user or model identifier) during sampling to link an output to a specific source \citep{wang2024codable,yoo2024mpac}. However, even a single bit error can cause misattribution. Reliable tracing therefore requires complete message recovery rather than high bit accuracy alone.

Complete message recovery is challenging because it depends on how watermark signals are shared across bits during encoding and how token-level observations are combined during decoding. Existing encoding designs face a trade-off between signal sharing and decoding efficiency. Whole-message encoding enables joint recovery, but scoring every possible message incurs exponential decoding complexity \citep{fernandez2023three,wang2024codable,gilani2026arcmark}. Other methods assign tokens to individual bits or segments \citep{yoo2024mpac,jiang2025stealthink,xu2026xmark}, which limits the watermark signals available to each \citep{huang-etal-2026-revisiting}. Recent methods instead encode all bits into each watermarked token \citep{gloaguen2026everybit,clockmark}. Decoding bits or segments separately in either approach can yield high bit accuracy but low complete message recovery rates.

Text editing further worsens this challenge by removing watermark signals and introducing noise. In context-dependent watermarks \citep{yoo2024mpac,dathathri2024scalable}, edits can also disrupt signals in subsequent unchanged tokens \citep{clockmark}, leaving an unknown mixture of signal and noise \citep{li2026robust}. Existing decoders directly aggregate token-level observations without assessing their individual significance, conflating a few strong surviving signals with many random fluctuations. Consequently, editing noise can dominate the aggregated score and degrade complete message recovery.

{\spaceskip=\fontdimen2\font plus \fontdimen3\font minus 0.09em \looseness=-1 To address these challenges, we propose PathMark, a multi-bit watermarking framework that combines structured encoding with two-stage list decoding. During encoding, PathMark represents each message as a path through a finite-state trellis whose successive transitions carry overlapping groups of bits. Because adjacent transitions share bits, changing even a single bit alters multiple transitions along the path. This overlap enables sharing watermark signals across bits, while the finite-state structure avoids exhaustive search during decoding. PathMark then uses this full path and the preceding token to guide token sampling while preserving the original LLM sequence distribution.\par}

During decoding, the trellis enables efficient Viterbi search under an additive path score, but editing noise can obscure strong surviving signals. To mitigate this noise, PathMark evaluates the statistical significance of each adjacent token pair's support for a candidate before aggregation. This evaluation applies a nonlinear function to each pair's summed contributions, making the resulting pair-level objective generally non-additive across transitions and preventing direct Viterbi optimization. PathMark therefore separates candidate search from final message selection through two-stage list decoding. It first uses list Viterbi search \citep{seshadri1994list} to shortlist top candidates under the additive path score, and then selects the one that maximizes the pair-level objective. This design enables efficient, noise-resilient complete message recovery, while the same objective supports watermark detection with theoretical false-positive rate control.

Our main contributions are as follows:
\begin{itemize}
    \item We propose PathMark, a multi-bit watermarking framework that enables cross-bit signal sharing through structured encoding and uses the entire message path to guide the sampling of each watermarked token. We prove that this process preserves the original LLM sequence distribution.
    \item We develop a two-stage list decoder that uses aggregated observations for efficient candidate search and individual token-pair scores for robust message selection. We also establish theoretical false-positive rate control for watermark detection after message selection.
    \item Experiments against 16 multi-bit baselines show that PathMark achieves stronger editing robustness while preserving generation quality. After paraphrasing, it improves the complete message recovery rate by 37.20 percentage points over the strongest baseline.
\end{itemize}

\begin{figure*}[t]
\centering
\includegraphics[width=\textwidth]{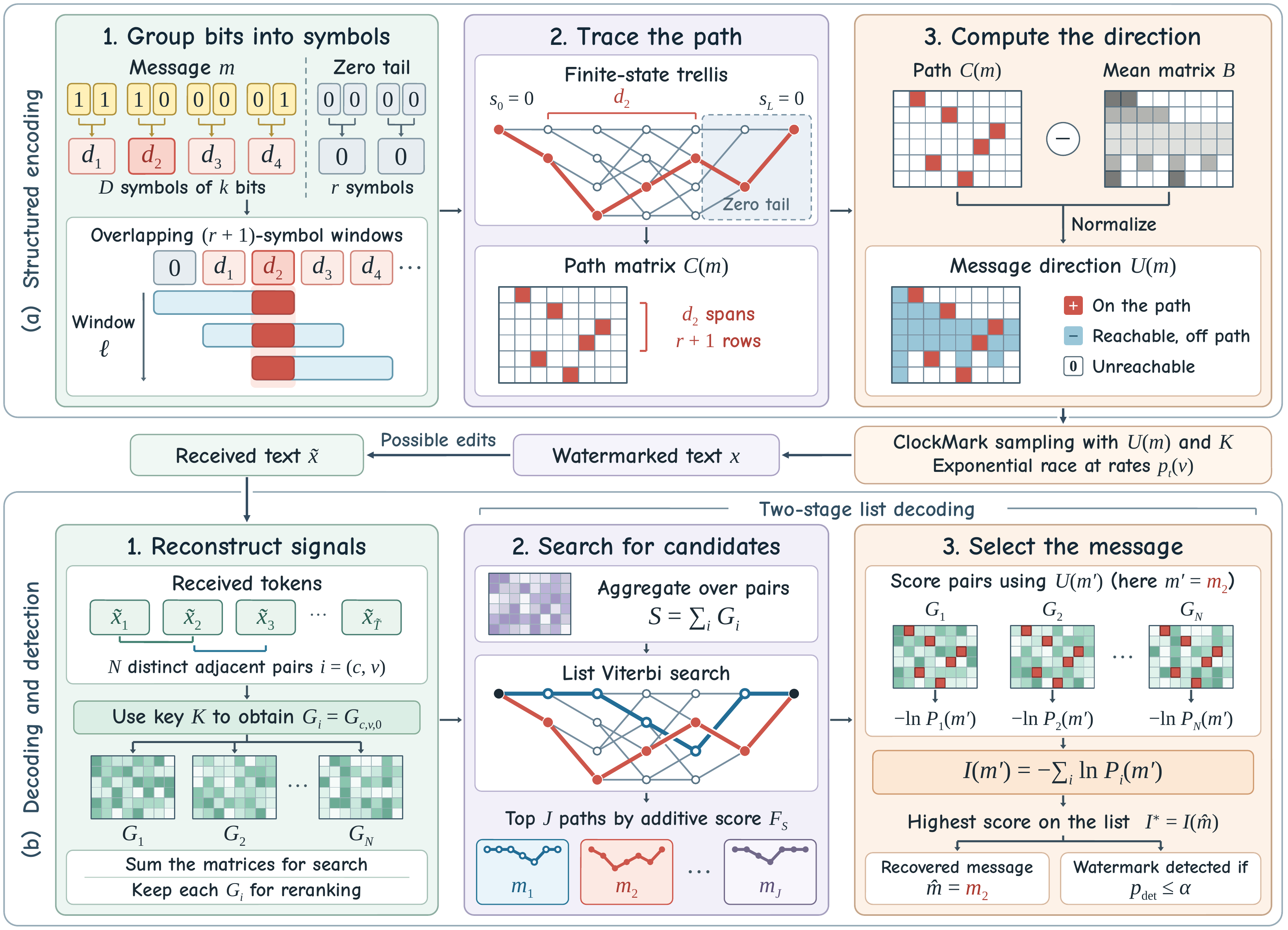}
\caption{\textbf{Overview of \method{}.} \textbf{(a) Structured encoding.} \method{} groups message bits into symbols and overlapping windows, each specifying one transition along the red trellis path. The highlighted symbol spans successive windows across multiple rows of the path matrix; centering and normalizing the matrix yields the message direction for token sampling. \textbf{(b) Decoding and detection.} From the possibly edited text and secret key, the decoder reconstructs one matrix per distinct adjacent token pair. List Viterbi search uses their sum to shortlist candidate paths, ranking the blue path first. Combining per-pair support scores from the individual matrices reranks the shortlist, promoting the red path to first place; the decoder returns its message and reuses this score for watermark detection.}
\label{fig:pathmark}
\end{figure*}

\section{Related Work}
\label{sec:related}

\subsection{Multi-bit Message Encoding}
{\spaceskip=\fontdimen2\font plus \fontdimen3\font minus 0.10em \looseness=-1 How message bits are grouped affects both complete message recovery and decoding complexity. Whole-message encoding uses message-dependent hashing, shifts of pseudorandom scores, or random linear codes \citep{wang2024codable,fernandez2023three,gilani2026arcmark}. This approach enables joint recovery but often requires exhaustive search.
To reduce this cost, position allocation methods assign tokens to individual bits or segments \citep{yoo2024mpac,jiang2025stealthink,xu2026xmark}. Balanced allocation and error-correcting codes improve recovery \citep{qu2025robust}, but each coded segment still relies on only a subset of tokens \citep{huang-etal-2026-revisiting}. More recent methods encode all bits in each watermarked token \citep{gloaguen2026everybit,clockmark}. With separate bit decisions, however, a weak signal for a single bit can still prevent complete message recovery.\par}

{\spaceskip=\fontdimen2\font plus \fontdimen3\font minus 0.10em \looseness=-1 Trellis coding \citep{forney1973viterbi} has been applied to image watermarking \citep{miller2004applying} and text watermarking \citep{zhai2026dmw}. PathMark uses structured encoding to share watermark signals across bits without exhaustive search. It maps overlapping groups of bits to successive transitions along a finite-state path. Each bit thus draws signals from multiple transitions during joint decoding, while the entire path guides the sampling of each watermarked token.\par}

\subsection{Multi-bit Message Decoding}
{\spaceskip=\fontdimen2\font plus \fontdimen3\font minus 0.10em \looseness=-1 Multi-bit watermarking methods differ in how they combine token-level observations during decoding. Position allocation methods decode each bit or segment from its assigned tokens using majority voting \citep{yoo2024mpac,feng2025bimark,park2026watermod}, token counting \citep{jiang2025stealthink,xu2026xmark}, normalized hit rates \citep{cui2026mc2mark}, or aggregated scores \citep{jiang2026mirrormark,zhu2026quantilemark}. In contrast, EBEW and ClockMark extract signals for all message bits from each watermarked token \citep{gloaguen2026everybit,clockmark}. With separate bit or segment decisions, a single error can prevent complete message recovery. To address this limitation, some methods introduce error-correcting codes (ECCs) \citep{qu2025robust,agrawal2026mosaic,wang2026pura,park2026weavemark}. However, methods employing outer ECCs still directly aggregate token-level observations before error correction. Noise can obscure watermark signals during this aggregation, producing bit errors that the ECC cannot correct. Some whole-message decoders instead aggregate observations across tokens for each candidate message \citep{wang2024codable,gilani2026arcmark}.\par}

In contrast, PathMark separates candidate generation from noise-resilient selection through two-stage list decoding. It first uses list Viterbi search \citep{seshadri1994list} over the finite-state trellis to shortlist top candidates under an additive path score, avoiding exhaustive search. It then reranks these candidates using a pair-level objective that evaluates each adjacent token pair individually against the candidate path before aggregation. By prioritizing reliable signals over noise, this design limits the influence of text editing and enables robust complete message recovery.

\begingroup
\setlength{\abovedisplayskip}{7pt plus 2pt minus 5pt}
\setlength{\belowdisplayskip}{\abovedisplayskip}
\setlength{\abovedisplayshortskip}{0pt plus 3pt}
\setlength{\belowdisplayshortskip}{4pt plus 3pt minus 3pt}
\section{Method}
\label{sec:method}
\method{} encodes each message as a path through a finite-state trellis (Figure~\ref{fig:pathmark}). Successive transitions encode overlapping groups of bits, enabling cross-bit signal sharing. \method{} uses the full path to guide token sampling. During decoding, list Viterbi search uses the additive path score to shortlist candidate messages. The decoder then evaluates individual token pairs to select the candidate that maximizes the pair-level objective. This maximum serves as the detection statistic.

\paragraph{Problem setup.}
\method{} embeds a message $m\in\{0,1\}^b$ in a sequence $x=x_{1:T}$ generated by an LLM $M$. Given the possibly edited text $\widetilde x$, the decoder aims to recover the complete message $m$ and test for a watermark. It knows the secret key $K$, tokenizer, and message length $b$, but has no access to the prompt or $M$.

\subsection{Structured Encoding}
\label{sec:structured-coding}
\paragraph{From bits to overlapping windows.}
Given a $b$-bit message $m$, we group every $k$ consecutive bits into a symbol $d_j \in \{0, \ldots, q-1\}$ with $q = 2^k$, forming a sequence $(d_1, \ldots, d_D)$ of length $D = b/k$. To couple adjacent symbols, we slide a window of length $r + 1$ by one symbol per step. Padding both ends with $r$ zeros yields $L = D + r$ overlapping windows $(d_{\ell-r}, \ldots, d_\ell)$ for $\ell = 1, \ldots, L$, ensuring that every message symbol appears in $r + 1$ windows.

\paragraph{From windows to a trellis path.}
Consecutive windows share $r$ symbols, which define the state of a trellis \citep{forney1973viterbi}. Before step $\ell$, the state $s_{\ell-1}$ encodes the $r$ preceding symbols $(d_{\ell-r}, \ldots, d_{\ell-1})$ as a base-$q$ integer with $d_{\ell-r}$ as the most significant digit, giving $Q = q^r$ states per step. The $r$ leading zeros give $s_0=0$. At step $\ell$, the entire window $(d_{\ell-r},\ldots,d_\ell)$ determines the transition index $a_\ell(m)$, while its last $r$ symbols determine the next state $s_\ell$.
\begin{equation}
 a_\ell(m) = q s_{\ell-1} + d_\ell, \quad
 s_\ell = a_\ell(m) \bmod Q.
 \label{eq:state}
\end{equation}
The $r$ trailing zeros return every path to $s_L=0$. Since $d_\ell=a_\ell(m)\bmod q$ for $\ell\le D$, complete message recovery reduces to finding the corresponding trellis path.

This trellis representation offers two key advantages. First, each transition jointly encodes neighboring bits, allowing them to share watermark signals. Each bit in $d_j$ thus draws signals from $r+1$ consecutive transitions, from step $j$ to step $j+r$, even if the signal at one transition is weak (Figure~\ref{fig:pathmark}(a)). Second, for fixed $k$ and $r$, the path length $L$ grows linearly with $b$ while the state space stays fixed at $Q$, enabling efficient trellis search during decoding.

\paragraph{From a trellis path to a message direction.}
To guide the sampling of each watermarked token with the entire message path, we first represent the path as an $L\times qQ$ binary matrix $C(m)$ with entries $C(m)_{\ell,a}=\mathbf{1}\{a=a_\ell(m)\}$ \citep{kim2011joint}. All path matrices share a component that does not help distinguish messages. We remove this component by subtracting the mean path matrix $B=\mathbb E_m[C(m)]$ under a uniform distribution over messages. To ensure unit variance for the Gaussian projections used in token sampling, we normalize the centered matrix by its Frobenius norm $c_*=\lVert C(m)-B\rVert_F$, obtaining the message direction
\begin{equation}
 U(m) = \frac{C(m) - B}{c_*}.
 \label{eq:direction}
\end{equation}
Appendix~\ref{app:score} details the construction of $B$ and shows that both $B$ and $c_*$ are independent of $m$. Consequently, centering and normalization preserve the ranking of candidate messages under the additive path score, enabling efficient candidate search during decoding (Section~\ref{sec:recovery}).

\subsection{Watermark Embedding}
\label{sec:embedding}
To embed the message direction $U(m)$ while preserving the original LLM sequence distribution, \method{} builds on the exponential-race sampling framework of ClockMark \citep{clockmark}. Specifically, we project a random matrix onto $U(m)$ to set each candidate token's countdown, allowing the entire trellis path to guide token sampling.

\paragraph{Sampling with the full path.}
Given the prompt and prefix $x_{<t}$ at step $t\ge 2$, the LLM assigns candidate $v$ probability $p_t(v)=P_M(v\mid x_{<t})$, and $c=x_{t-1}$ serves as the watermark context. For each pair $(c,v)$, a counter $n_{c,v}$ tracks prior selections of $v$ in context $c$, starting at zero. Given $n=n_{c,v}$, the secret key $K$ determines a pseudorandom matrix $G_{c,v,n}$ matching $U(m)$ in size. Under the \emph{independent Gaussian model}, a random key $K\sim P_K$ yields i.i.d.\ standard normal entries within and across these matrices. Projecting $G_{c,v,n}$ onto $U(m)$ aggregates contributions across all $L$ transitions along the message path to set the initial countdown for $v$,
\begin{equation}
 E_{c,v,n}=-\ln\Phi\big(\langle G_{c,v,n},U(m)\rangle_F\big),
 \label{eq:countdown}
\end{equation}
where $\Phi$ is the standard normal CDF and $\langle\cdot,\cdot\rangle_F$ is the Frobenius inner product.

Each pair $(c,v)$ maintains a remaining countdown $R_{c,v}$, initialized to $E_{c,v,0}$ and resumed on subsequent visits. Each candidate with $p_t(v)>0$ counts down at rate $p_t(v)$, reaching zero after time $R_{c,v}/p_t(v)$. Selecting the first to finish yields the next token and elapsed time,
\begin{equation}
 x_t=\argmin_{v:p_t(v)>0}\frac{R_{c,v}}{p_t(v)},\quad
 \Delta_t=\frac{R_{c,x_t}}{p_t(x_t)} .
 \label{eq:race}
\end{equation}
We then save $R_{c,v}-p_t(v)\Delta_t$ for each unselected positive-probability candidate, increment $n_{c,x_t}$ to renew $R_{c,x_t}$ via Equation~\eqref{eq:countdown}, and leave all other countdowns unchanged, as summarized in Algorithm~\ref{alg:sender} (Appendix~\ref{app:sender}).

\begin{theorem}[Distribution preservation]
\label{thm:distribution}
Under the independent Gaussian model, averaging the watermarked sequence distribution $P_{M,w}$ over the secret key yields the original LLM sequence distribution $P_M$. For any fixed prompt, message $m$, and sequence $x_{1:T}$,
\begin{equation}
 \mathbb E_{K\sim P_K}\!\left[P_{M,w}(x_{1:T}\mid m,K)\right]
 = P_M(x_{1:T}).
 \label{eq:preservation}
\end{equation}
\end{theorem}
The proof is given in Appendix~\ref{app:preservation}.

\subsection{Two-Stage List Decoding}
\label{sec:recovery}
\paragraph{Connecting the two stages.}
Directly summing token-pair projections enables efficient trellis search, yet negative projections from edited pairs can offset strong surviving signals. To limit editing noise, \method{} evaluates the statistical significance of each pair before aggregation. Because this nonlinear pair-level objective depends on the entire path rather than decomposing across transitions, standard Viterbi search may prematurely discard the optimal path (Appendix~\ref{app:continuation}).

To combine efficiency with robustness, \method{} decodes in two stages (Figure~\ref{fig:pathmark}(b)). Stage~1 uses list Viterbi search to shortlist complete messages with the highest total projections, and Stage~2 reranks them under the pair-level objective to jointly recover the message. Although Stage~1 optimizes an additive surrogate rather than the pair-level objective itself, maximizing the total projection is equivalent to maximizing a tractable lower bound on that objective (Appendix~\ref{app:jensen}). This two-stage design thus narrows the exponential search space to promising candidates while confining nonlinear scoring to a small list.

\paragraph{Pair-level observations.}
Let $\mathcal P$ denote the set of $N=|\mathcal P|$ distinct ordered pairs of adjacent tokens in $\widetilde x$. Following ClockMark \citep{clockmark}, the decoder reconstructs the initial matrix $G_i=G_{c,v,0}$ for each pair $i=(c,v)\in\mathcal P$ from the secret key $K$ without needing the sampling history.

For a candidate message $m'$, substituting Equation~\eqref{eq:direction} into the projection of $G_i$ onto $U(m')$ combines one entry of $G_i$ per transition along the path,
{\small
\begin{equation}
 z_i(m') = \langle G_i,U(m')\rangle_F
 = \frac{\sum_{\ell=1}^L (G_i)_{\ell,a_\ell(m')}-o_i}{c_*},
 \label{eq:projection}
\end{equation}
}
where $o_i=\langle G_i,B\rangle_F$ is independent of $m'$ and computed once per pair. By Equation~\eqref{eq:countdown}, a larger $z_i(m')$ corresponds to a shorter initial countdown and thus stronger support for $m'$. From these observations, Stage~1 aggregates $G_i$ before projection for efficient search, whereas Stage~2 scores each $z_i(m')$ before aggregation for robustness.

\paragraph{Stage 1: Candidate search.}
To shortlist the top $J$ complete messages under the total projection $\sum_{i\in\mathcal P} z_i(m')$ without evaluating all $2^b$ candidates, we exploit the finite-state trellis from Section~\ref{sec:structured-coding}. Because a candidate path selects the same transition $a_\ell(m')$ in every $G_i$, we precompute $S = \sum_{i\in\mathcal P} G_i$, where $S_{\ell,a}$ scores transition $a$ at step $\ell$. Summing along a candidate path gives the additive path score
\begin{equation*}
 F_S(m') = \sum_{\ell=1}^L S_{\ell,a_\ell(m')}.
\end{equation*}
By linearity of the inner product, summing Equation~\eqref{eq:projection} over $\mathcal P$ yields
{\small
\begin{equation}
 \sum_{i\in\mathcal P} z_i(m') = \langle S,U(m')\rangle_F
 = \frac{F_S(m')-\langle S,B\rangle_F}{c_*}.
 \label{eq:linear}
\end{equation}
}
Since $B$ and $c_*$ are independent of $m'$, $F_S$ and the total projection rank messages identically.

Because $F_S$ is additive across transitions, the Viterbi algorithm \citep{forney1973viterbi} finds the highest-scoring valid trellis path in $O(LqQ)$ time given $S$, scaling linearly in $b$ for fixed $k$ and $r$. However, negative projections from edited pairs in Equation~\eqref{eq:linear} can offset strong surviving signals, causing the embedded path to lose its top rank. We therefore use list Viterbi search \citep{seshadri1994list}, reusing the resulting dynamic-programming table to collect the $J$ highest-scoring complete paths into the candidate list $\mathcal L_J$ for Stage~2, where $1 \le J \le 2^b$. Appendix~\ref{app:viterbi} analyzes the additional enumeration~cost.

\begin{table*}[t]
\captionsetup{skip=6pt}
\centering\footnotesize
\renewcommand{\arraystretch}{1.04}
\def\settingtablebody{
\toprule
\multicolumn{1}{@{}c}{\multirow[c]{2}{*}[-\dimexpr(\aboverulesep+\belowrulesep+\cmidrulewidth)/2\relax]{Method}} & \multicolumn{4}{c}{\textbf{32 bits}} & \multicolumn{4}{c}{\textbf{64 bits}} \\
\cmidrule(lr){2-5}\cmidrule(lr){6-9}
 & PPL$\downarrow$ & EMR$\uparrow$ & AUC$\uparrow$ & TPR$\uparrow$ & PPL$\downarrow$ & EMR$\uparrow$ & AUC$\uparrow$ & TPR$\uparrow$ \\
\midrule
NoWM & 13.42 & -- & -- & -- & 13.42 & -- & -- & -- \\
\midrule
BalanceMarking & 14.72 & 1.00 & -- & -- & 14.36 & 0.00 & -- & -- \\
CredID & 14.84 & 4.00 & -- & -- & 15.06 & 0.00 & -- & -- \\
PURA & 13.16 & 0.00 & -- & -- & 13.46 & 0.00 & -- & -- \\
RSBH & 14.28 & 0.00 & -- & -- & 14.38 & 0.00 & -- & -- \\
WaterMod & 21.63 & 18.60 & -- & -- & 21.72 & 0.00 & -- & -- \\
MC$^2$Mark & 11.84 & 67.40 & -- & -- & 11.45 & 10.60 & -- & -- \\
\midrule
BiMark & 13.30 & 33.20 & 99.80 & 99.60 & 13.20 & 0.00 & \textbf{100.00} & \textbf{99.80} \\
MOSAIC & 15.73 & 11.60 & 57.70 & 16.00 & 15.80 & 0.00 & 50.05 & 0.20 \\
MPAC & 18.12 & 14.20 & 99.85 & 99.40 & 17.50 & 0.00 & 99.22 & 95.00 \\
QuantileMark & 13.28 & 0.00 & 48.80 & 0.80 & 13.31 & 0.00 & 50.28 & 1.00 \\
StealthInk & 13.34 & 4.60 & 99.41 & 91.60 & 13.62 & 0.00 & 98.17 & 83.40 \\
WeaveMark & 13.61 & 95.80 & \textbf{99.99} & \textbf{99.80} & 13.60 & 35.20 & 99.97 & 99.40 \\
XMark & 17.04 & 11.40 & 99.54 & 94.80 & 17.12 & 0.00 & 98.77 & 86.20 \\
MirrorMark & 13.19 & 19.80 & 99.97 & 99.60 & 13.27 & 0.00 & 99.95 & 99.40 \\
EBEW & 13.68 & 96.20 & 99.87 & 99.60 & 13.59 & 79.80 & 99.94 & 99.20 \\
ClockMark & 13.01 & 98.40 & 99.87 & \textbf{99.80} & 13.12 & 80.40 & 99.99 & \textbf{99.80} \\
\midrule
\method{} & 13.30 & \textbf{99.60} & 99.94 & 99.60 & 13.43 & \textbf{96.20} & 99.88 & 99.20 \\
\bottomrule
}
\setlength{\tabcolsep}{0pt}
\sbox{0}{\begin{tabular}{@{}lrrrrrrrr@{}}\settingtablebody\end{tabular}}
\setlength{\tabcolsep}{\dimexpr(0.96\textwidth-\wd0)/16\relax}
\begin{tabular}{@{}lrrrrrrrr@{}}\settingtablebody\end{tabular}
\caption{Unedited text from Gemma 2 9B Base on LFQA. PPL denotes mean perplexity. NoWM is the unwatermarked baseline. Exact-message recovery rate (EMR), area under the ROC curve (AUC), and true positive rate (TPR) at a target false positive rate (FPR) of 1\% are percentages. Bold marks the best EMR, AUC, and TPR before rounding. Dashes indicate unavailable or inapplicable results.}
\label{tab:clean}
\end{table*}

\paragraph{Stage 2: Message selection.}
To limit editing noise when reranking $\mathcal L_J$, we score each pair's statistical significance before aggregation. For each $m'\in\mathcal L_J$ and $i\in\mathcal P$, we reconstruct the initial countdown $E_i(m')=-\ln\Phi(z_i(m'))$, which follows $\operatorname{Exp}(1)$ under the null hypothesis for any message fixed independently of $K$ (Section~\ref{sec:detection}). Because shorter countdowns favor selection (Section~\ref{sec:embedding}), we quantify pair $i$'s support for $m'$ via its lower-tail probability
\begin{equation}
 P_i(m')=1-e^{-E_i(m')}=\Phi(-z_i(m')).
 \label{eq:pair}
\end{equation}
Smaller values of $P_i(m')$ indicate stronger support. Following \citet{fisher1932statistical}, we combine these probabilities by summing their negative logarithms to obtain the pair-level objective
\begin{equation}
 I(m')=-\sum_i\ln P_i(m')=\sum_i g(z_i(m')),
 \label{eq:independent}
\end{equation}
where $g(z)=-\ln\Phi(-z)$ is increasing and strictly convex (Appendix~\ref{app:bound}). Unusually short countdowns receive large positive scores, whereas the scores of increasingly negative projections approach zero. These projections cannot cancel strong surviving signals as in Equation~\eqref{eq:linear}.

We recover the complete message by selecting the maximizer in $\mathcal L_J$,
\begin{equation}
 \widehat m=\argmax_{m'\in\mathcal L_J}I(m'),\qquad I^*=I(\widehat m).
 \label{eq:recovery}
\end{equation}
Given $G_i$ and $o_i$, Equation~\eqref{eq:projection} requires $L$ lookups per pair and candidate, so evaluating all $J$ candidates and selecting $\widehat m$ takes $O(JNL)$ time, as summarized in Algorithm~\ref{alg:receiver} (Appendix~\ref{app:receiver}).

\subsection{Watermark Detection}
\label{sec:detection}
Because Stage~2 selects $\widehat m$ maximizing the pair-level objective over $\mathcal L_J$, the decoder returns a message even on unwatermarked text. Whereas message recovery identifies the best-supported candidate, watermark detection tests whether that support is unlikely by chance. Since Equation~\eqref{eq:independent} already aggregates per-pair statistical significance, \method{} reuses $I^*=I(\widehat m)$ from Equation~\eqref{eq:recovery} directly, without revisiting token pairs or computing a separate statistic. We first derive the fixed-message null distribution and then account for two-stage selection.

\begin{table*}[t]
\captionsetup{skip=6pt}
\centering\fontsize{8}{10}\selectfont
\renewcommand{\arraystretch}{0.90}
\def\settingtablebody{
\toprule
\multicolumn{1}{@{}c}{\multirow[c]{3}{*}[-\dimexpr\aboverulesep+\belowrulesep+\cmidrulewidth\relax]{Method}} & \multicolumn{6}{c}{\textbf{Random Deletion}} & \multicolumn{6}{c}{\textbf{Substitution}} & \multicolumn{3}{c}{\multirow[c]{2}{*}[-\dimexpr(\aboverulesep+\belowrulesep+\cmidrulewidth)/2\relax]{\textbf{Paraphrasing}}} \\
\cmidrule(lr){2-7}\cmidrule(lr){8-13}
 & \multicolumn{3}{c}{10\%} & \multicolumn{3}{c}{30\%} & \multicolumn{3}{c}{10\%} & \multicolumn{3}{c}{30\%} & \multicolumn{3}{c}{} \\
\cmidrule(lr){2-4}\cmidrule(lr){5-7}\cmidrule(lr){8-10}\cmidrule(lr){11-13}\cmidrule(lr){14-16}
 & EMR$\uparrow$ & AUC$\uparrow$ & TPR$\uparrow$ & EMR$\uparrow$ & AUC$\uparrow$ & TPR$\uparrow$ & EMR$\uparrow$ & AUC$\uparrow$ & TPR$\uparrow$ & EMR$\uparrow$ & AUC$\uparrow$ & TPR$\uparrow$ & EMR$\uparrow$ & AUC$\uparrow$ & TPR$\uparrow$ \\
\midrule
BalanceMarking & 0.00 & -- & -- & 0.00 & -- & -- & 0.00 & -- & -- & 0.00 & -- & -- & 0.00 & -- & -- \\
CredID & 0.00 & -- & -- & 0.00 & -- & -- & 0.00 & -- & -- & 0.00 & -- & -- & 0.00 & -- & -- \\
PURA & 0.00 & -- & -- & 0.00 & -- & -- & 0.00 & -- & -- & 0.00 & -- & -- & 0.00 & -- & -- \\
RSBH & 0.00 & -- & -- & 0.00 & -- & -- & 0.00 & -- & -- & 0.00 & -- & -- & 0.00 & -- & -- \\
WaterMod & 0.00 & -- & -- & 0.00 & -- & -- & 0.00 & -- & -- & 0.00 & -- & -- & 0.00 & -- & -- \\
MC$^2$Mark & 16.00 & -- & -- & 0.00 & -- & -- & 0.80 & -- & -- & 0.00 & -- & -- & 0.20 & -- & -- \\
\midrule
BiMark & 6.00 & \textbf{99.90} & 98.40 & 0.00 & 97.02 & 81.00 & 1.60 & 99.48 & 95.80 & 0.00 & 81.24 & 22.60 & 0.00 & 91.68 & 57.00 \\
MOSAIC & 0.40 & 50.67 & 2.00 & 0.00 & 50.07 & 0.80 & 0.00 & 50.17 & 1.00 & 0.00 & 50.07 & 0.80 & 0.00 & 50.27 & 1.20 \\
MPAC & 7.60 & 99.58 & 96.20 & 0.20 & 95.83 & 66.60 & 1.60 & 97.40 & 79.40 & 0.00 & 76.88 & 17.60 & 0.00 & 84.68 & 36.00 \\
QuantileMark & 0.00 & 49.07 & 0.60 & 0.00 & 48.35 & 1.40 & 0.00 & 48.73 & 1.60 & 0.00 & 50.21 & 1.20 & 0.00 & 50.16 & 0.40 \\
StealthInk & 0.00 & 92.95 & 42.40 & 0.00 & 59.61 & 1.60 & 0.00 & 78.50 & 12.60 & 0.00 & 53.15 & 1.40 & 0.00 & 62.42 & 3.20 \\
WeaveMark & 72.00 & 99.88 & 97.20 & 2.20 & 95.75 & 59.60 & 26.80 & 98.75 & 84.00 & 0.20 & 80.34 & 18.60 & 3.60 & 93.07 & 47.80 \\
XMark & 0.80 & 96.15 & 66.60 & 0.00 & 71.93 & 6.20 & 0.20 & 85.53 & 27.60 & 0.00 & 58.00 & 2.80 & 0.00 & 66.58 & 6.20 \\
MirrorMark & 0.00 & 88.58 & 31.60 & 0.00 & 62.82 & 2.60 & 0.00 & 76.99 & 11.60 & 0.00 & 56.70 & 1.60 & 0.00 & 66.10 & 3.20 \\
EBEW & 63.20 & 99.80 & 98.00 & 0.00 & 78.82 & 17.80 & 10.20 & 96.51 & 81.40 & 0.00 & 57.63 & 2.80 & 1.20 & 78.47 & 26.00 \\
ClockMark & 96.00 & 99.87 & \textbf{99.40} & 69.60 & \textbf{99.71} & 95.80 & 85.00 & \textbf{99.75} & \textbf{98.20} & 7.00 & \textbf{92.10} & \textbf{53.20} & 35.40 & \textbf{96.44} & 75.40 \\
\midrule
\method{} & \textbf{99.00} & 99.86 & \textbf{99.40} & \textbf{95.20} & 98.84 & \textbf{96.80} & \textbf{97.60} & 99.58 & \textbf{98.20} & \textbf{45.20} & 84.69 & 50.80 & \textbf{72.60} & 92.89 & \textbf{76.80} \\
\bottomrule
}
\setlength{\tabcolsep}{0pt}
\sbox{0}{\begin{tabular}{@{}lrrrrrrrrrrrrrrr@{}}\settingtablebody\end{tabular}}
\setlength{\tabcolsep}{\dimexpr(\textwidth-\wd0)/30\relax}
\begin{tabular}{@{}lrrrrrrrrrrrrrrr@{}}\settingtablebody\end{tabular}
\caption{Robustness to editing on LFQA with Gemma 2 9B Base and 32-bit messages. Exact-message recovery rate (EMR), area under the ROC curve (AUC), and true positive rate (TPR) at a target false positive rate (FPR) of 1\% are percentages. Bold marks the best EMR, AUC, and TPR before rounding. Dashes indicate unavailable or inapplicable results. See Table~\ref{tab:robust-gemma_base-LFQA} for 50\% deletion and substitution.}
\label{tab:editing}
\end{table*}

\paragraph{Null distribution for a fixed message.}
Under the null hypothesis $H_0$, $\widetilde x$ is independent of $K$, so conditioning on $\widetilde x$ fixes the $N$ distinct pairs in $\mathcal P$ (for $N>0$). Fix a message $m'$ independently of $K$. Under the independent Gaussian model (Section~\ref{sec:embedding}), the matrices $G_i$ are independent across pairs. Since $U(m')$ has unit Frobenius norm, the projections $z_i(m')=\langle G_i,U(m')\rangle_F$ are i.i.d.\ $\mathcal N(0,1)$. Consequently, $E_i(m')$ are i.i.d.\ $\operatorname{Exp}(1)$, and $P_i(m')$ in Equation~\eqref{eq:pair} are i.i.d.\ uniform on $(0,1)$ (Appendix~\ref{app:fixed}). By Fisher's method, Equation~\eqref{eq:independent} satisfies
\begin{equation}
 2 I(m')\mid\widetilde x\sim\chi^2_{2N}.
 \label{eq:fixed-chi}
\end{equation}
Hence $H_N(u)=\Pr(\chi^2_{2N}\ge 2u)$ gives the exact tail probability for a fixed message under $H_0$, requiring no empirical calibration.

\paragraph{Detection after message selection.}
Equation~\eqref{eq:fixed-chi} does not apply directly to $I^*$ because $\widehat m$ is selected from the data rather than fixed in advance. Stage~1 already favors messages with a high lower bound on $I$ (Appendix~\ref{app:jensen}). Even for $J=1$, using $H_N(I^*)$ as a $p$-value can inflate the false-positive rate (Appendix~\ref{app:fpr-proof}). Correcting for $J$ alone therefore offers no general guarantee.

Because every $\mathcal L_J$ is a subset of all $2^b$ messages, $I^*\ge u$ implies that at least one of the $2^b$ messages scores at least $u$. Applying a union bound over this fixed space yields the Bonferroni-corrected $p$-value
\begin{equation}
 p_{\mathrm{det}}=\min\{1,\,2^b H_N(I^*)\}.
 \label{eq:pvalue}
\end{equation}
Although the correction covers all $2^b$ messages, Algorithm~\ref{alg:detection} (Appendix~\ref{app:watermark-detection}) evaluates $H_N$ only once at $I^*$, preserving the efficiency of Algorithm~\ref{alg:receiver}. No additional message search or empirical threshold calibration is required. \method{} declares a watermark if $p_{\mathrm{det}}\le\alpha$; for $N=0$, it returns no message and sets $p_{\mathrm{det}}=1$.

\begin{theorem}[False-positive rate control]
\label{thm:fpr}
Fix the code and message length $b$ independently of $K$. Under $H_0$ and the independent Gaussian model of Section~\ref{sec:embedding}, for any list size $1\le J\le 2^b$ and significance level $\alpha\in(0,1)$,
\begin{equation*}
 \Pr_K(p_{\mathrm{det}}\le\alpha\mid\widetilde x)\le\alpha .
\end{equation*}
\end{theorem}
Because the union bound requires no independence across candidates, Theorem~\ref{thm:fpr} holds for any list size $J$ even though messages share the same matrices $G_i$ and have correlated scores (Appendix~\ref{app:fpr-proof}).
\endgroup

\section{Experiments}
\label{sec:experiments}

\subsection{Experimental Setup}
\label{sec:setup}
We compare \method{} with 16 multi-bit watermarking baselines using Gemma 2 9B Base on LFQA. Appendices~\ref{app:settings} and~\ref{app:baseline-config} detail the setup and baseline settings (Table~\ref{tab:configs}). We set thresholds on unwatermarked texts to keep each detector's empirical false positive rate (FPR) below 1\%. Appendix~\ref{app:analysis} (Tables~\ref{tab:calibration} and~\ref{tab:detection-power}) evaluates \method{}'s theoretical test (Section~\ref{sec:detection}) without empirical calibration.

\subsection{Text Quality, Complete Message Recovery, and Detection}
Table~\ref{tab:clean} shows that \method{} maintains text quality, with mean perplexity (PPL) of 13.30 and 13.43 at 32 and 64 bits, respectively, compared with 13.42 for unwatermarked text. \method{} achieves the highest exact-message recovery rate (EMR) at both lengths. ClockMark is second best in both cases. As the message length doubles, EMR drops from 99.60\% to 96.20\% for \method{} and from 98.40\% to 80.40\% for ClockMark, widening the gap from 1.20 to 15.80 percentage points. Detection remains near-perfect, with a true positive rate (TPR) of 99.60\% at 32 bits and 99.20\% at 64 bits. Appendix~\ref{app:clean-results} covers both models and datasets.

\suppressfloats[t]
\begin{table}[t]
\captionsetup{skip=6pt}
\centering\fontsize{9}{10.5}\selectfont
\renewcommand{\arraystretch}{1.12}
\setlength{\tabcolsep}{2pt}
\begin{tabular*}{\columnwidth}{@{\extracolsep{\fill}}l*{4}{c}@{}}
\toprule
\textbf{Variant} & \textbf{Clean} & \textbf{Del.} & \textbf{Sub.} & \textbf{Para.} \\
\midrule
w/o Centering & \textbf{100.00} & 93.40 & 41.00 & 70.80 \\
\midrule
w/o Structured Encoding & 94.60 & 47.80 & 7.60 & 27.20 \\
w/o Two-Stage List Decoding & 99.40 & 90.00 & 20.60 & 54.80 \\
w/o Both Components & 94.00 & 34.00 & 1.60 & 13.40 \\
\midrule
\method{} & 99.60 & \textbf{95.20} & \textbf{45.20} & \textbf{72.60} \\
\bottomrule
\end{tabular*}
\caption{Exact-message recovery rate (EMR, \%) for 32-bit messages on LFQA with Gemma 2 9B Base. We evaluate unedited text (Clean), 30\% random deletion (Del.), 30\% substitution (Sub.), and paraphrasing (Para.). \emph{Both} denotes structured encoding and two-stage list decoding. Bold marks the highest EMR per column.}
\label{tab:ablation}
\end{table}

\subsection{Robustness to Text Editing}
\method{} achieves the highest EMR for 32-bit messages under all five editing conditions in Table~\ref{tab:editing} and matches or exceeds the highest reported baseline TPR in four. After 30\% random deletion, \method{} recovers 95.20\% of messages, compared with 69.60\% for ClockMark. Under 30\% substitution, ClockMark leads by 2.40 percentage points in TPR, but \method{} recovers over six times as many messages (45.20\% versus 7.00\%). After DIPPER paraphrasing, \method{} achieves an EMR of 72.60\%, outperforming the strongest baseline, ClockMark (35.40\%), by 37.20 percentage points. See Appendix~\ref{app:attacks} for the edits and Appendix~\ref{app:editing-results} for all seven editing conditions.

\subsection{Ablation Study}
\label{sec:analysis}
\suppressfloats[t]
\paragraph{Impact of Centering.}
The mean path matrix $B$ captures what all message paths have in common. This shared component cannot help identify which message was embedded. Subtracting $B$ before normalization lets differences between paths guide token sampling. Centering moves message directions farther apart (Appendix~\ref{app:score}). In a new context, a sampled pair is then more likely to favor the embedded message over a fixed alternative (Appendix~\ref{app:alignment}, Proposition~\ref{prop:pair}). We omit centering in both sampling and decoding while retaining normalization (Table~\ref{tab:ablation}). Centering improves EMR by 4.20 percentage points after substitution and 1.80 points each after deletion and paraphrasing, with only a 0.40-point drop on clean text.

\paragraph{Impact of Structured Encoding and Two-Stage List Decoding.}
Without structured encoding ($r=0$), each symbol appears in only one transition, limiting cross-bit signal sharing. Even with two-stage list decoding, EMR drops from 95.20\% to 47.80\% after deletion and from 72.60\% to 27.20\% after paraphrasing.

We next retain structured encoding and decode the same texts with and without reranking. Returning the top path from Stage~1 reduces EMR by only 0.20 percentage points on clean text but by 5.20 after deletion, 17.80 after paraphrasing, and 24.60 after substitution. On the 500 texts with substitutions, pair-level reranking corrects 125 Stage~1 errors and introduces only two. Reranking can thus exploit surviving signals that editing noise obscures in the additive path score.

Removing both components yields the lowest EMR under every edit. Their complementary roles are clearest after substitution. Reranking raises EMR from 1.60\% to 7.60\% without structured encoding and from 20.60\% to 45.20\% with it.

\begin{table}[t]
\captionsetup{skip=5pt}
\centering\fontsize{9}{10.5}\selectfont
\renewcommand{\arraystretch}{1.12}
\setlength{\tabcolsep}{2pt}
\begin{tabular*}{\columnwidth}{@{\extracolsep{\fill}}l*{4}{c}@{}}
\toprule
\textbf{Setting} & \textbf{Clean} & \textbf{Del.} & \textbf{Sub.} & \textbf{Para.} \\
\midrule
$r=3$ & 98.00 & 89.00 & 41.00 & 58.00 \\
$r=4$ & \textbf{100.00} & \textbf{98.00} & \textbf{51.00} & 66.00 \\
$r=5$ & \textbf{100.00} & 89.00 & \textbf{51.00} & \textbf{73.00} \\
\bottomrule
\end{tabular*}
\caption{Impact of window overlap $r$ on exact-message recovery rate (EMR, \%) with $J=512$. We use the first 100 prompts from Table~\ref{tab:ablation} for all values of $r$.}
\label{tab:sensitivity}
\end{table}
\begin{table}[t]
\captionsetup{skip=5pt}
\centering\fontsize{9}{10.5}\selectfont
\renewcommand{\arraystretch}{1.12}
\setlength{\tabcolsep}{2pt}
\begin{tabular*}{\columnwidth}{@{\extracolsep{\fill}}l*{4}{c}@{}}
\toprule
\textbf{Setting} & \textbf{Clean} & \textbf{Del.} & \textbf{Sub.} & \textbf{Para.} \\
\midrule
$J=256$ & \textbf{100.00} & \textbf{98.00} & 48.00 & \textbf{66.00} \\
$J=512$ & \textbf{100.00} & \textbf{98.00} & 51.00 & \textbf{66.00} \\
$J=1024$ & \textbf{100.00} & \textbf{98.00} & \textbf{52.00} & \textbf{66.00} \\
\bottomrule
\end{tabular*}
\caption{Impact of list size $J$ on exact-message recovery rate (EMR, \%) with $r=4$. We use the same 100 prompts and edits as in Table~\ref{tab:sensitivity}.}
\label{tab:list-size}
\end{table}

\paragraph{Impact of Window Overlap and List Size.}
EMR plateaus at $r=4$ on clean and substituted text. Increasing $r$ to 5 raises EMR by 7 points after paraphrasing but lowers it by 9 after deletion (Table~\ref{tab:sensitivity}). Doubling $J$ from 512 to 1,024 adds just one point after substitution and none elsewhere (Table~\ref{tab:list-size}). We therefore use $r=4$ and $J=512$.

\section{Conclusion}
We presented \method{}, a multi-bit watermarking framework for tracing LLM outputs. It maps each message to a finite-state path that guides token sampling and lets neighboring bits share watermark signals. Two-stage list decoding uses aggregated observations for efficient search and individual token-pair scores for robust message selection. Under the independent Gaussian model, we prove that \method{} preserves the original LLM sequence distribution and controls the false-positive rate after message selection. Across two models and two datasets, \method{} outperforms all 16 baselines in complete recovery of 32-bit messages under every tested edit.

\clearpage

\appendix
\section{PathMark Algorithms}
\label{app:algorithms}
\begingroup
\renewcommand{\algorithmiccomment}[1]{\unskip\par\nobreak\noindent{\footnotesize$\triangleright$~#1}}
\subsection{Structured Encoding and Watermark Embedding}
\label{app:sender}
Algorithm~\ref{alg:sender} maps each overlapping window to one row of the path matrix $C(m)$ (Figure~\ref{fig:pathmark}(a)). Each message symbol thus contributes to $r+1$ consecutive rows. We compute the message direction $U(m)$ once and use it to set each new countdown in ClockMark's exponential race \citep{clockmark}.

\begin{algorithm}[H]
\caption{PathMark watermark embedding}
\label{alg:sender}
\fontsize{10}{12.5}\selectfont\raggedright
\begin{algorithmic}[1]
\REQUIRE LLM $M$ with a prompt, length $T$, message $m\in\{0,1\}^b$, parameters $k,r$, secret key $K$
\ENSURE Watermarked token sequence $x_{1:T}$
\item[] \textbf{Structured encoding}
\STATE $D\gets b/k$, \quad $q\gets 2^k$, \quad $Q\gets q^r$, \quad $L\gets D+r$
\STATE Read consecutive groups of $k$ bits in $m$ as symbols $d_1,\ldots,d_D\in\{0,\ldots,q-1\}$
\STATE Pad $(d_1,\ldots,d_D)$ with $r$ zero symbols at each end
\STATE $s_0\gets 0$, \quad $C(m)\gets\mathbf 0_{L\times qQ}$ \COMMENT{The initial state encodes the leading zeros}
\FOR{$\ell=1,\ldots,L$}
 \STATE $a_\ell(m)\gets q s_{\ell-1}+d_\ell$ \COMMENT{Encode the window $(d_{\ell-r},\ldots,d_\ell)$}
 \STATE $C(m)_{\ell,a_\ell(m)}\gets 1$
 \STATE $s_\ell\gets a_\ell(m)\bmod Q$ \COMMENT{Retain the $r$ shared symbols}
\ENDFOR
\STATE $U(m)\gets (C(m)-B)/c_*$ using Equation~\eqref{eq:mean-path} for $B$ and $c_*$ \COMMENT{Center and normalize the path matrix}
\item[] \textbf{Sampling with the full path}
\STATE Sample $x_1\sim p_1$ independently of $K$ and initialize an empty table for $(R_{c,v},n_{c,v})$
\FOR{$t=2,\ldots,T$}
 \STATE $c\gets x_{t-1}$, \quad $p_t(\cdot)\gets P_M(\cdot\mid x_{<t})$, \quad $\mathcal V_t\gets\{v:p_t(v)>0\}$
 \FOR{each $v\in\mathcal V_t$ with no saved countdown for $(c,v)$}
  \STATE $n_{c,v}\gets 0$, \quad $R_{c,v}\gets-\ln\Phi\big(\langle G_{c,v,0},U(m)\rangle_F\big)$ \COMMENT{Use the entire path}
 \ENDFOR
 \STATE $x_t\gets\argmin_{v\in\mathcal V_t} R_{c,v}/p_t(v)$, \quad $\Delta_t\gets R_{c,x_t}/p_t(x_t)$ \COMMENT{Select the first to finish}
 \STATE $R_{c,v}\gets R_{c,v}-p_t(v)\Delta_t$ for each $v\in\mathcal V_t\setminus\{x_t\}$
 \STATE Increment $n_{c,x_t}$, then set $R_{c,x_t}\gets E_{c,x_t,n_{c,x_t}}$ by Equation~\eqref{eq:countdown} \COMMENT{Renew the selected countdown}
\ENDFOR
\STATE \textbf{return} $x_{1:T}$
\end{algorithmic}
\end{algorithm}

\paragraph{Shared trellis parameters.}
We precompute $B$ and $c_*$ once for each $(b,k,r)$ and reuse them for embedding and recovery. Let $\mathcal A_\ell$ be the set of transitions consistent with the zero padding at step $\ell$. If the window contains $h_\ell$ message symbols, its $q^{h_\ell}$ reachable transitions are equally likely under a uniform message distribution (Appendix~\ref{app:score}). Thus
\begin{equation}
\begin{gathered}
 n_\ell=|\mathcal A_\ell|=q^{h_\ell},\quad
 B_{\ell,a}=\frac{\mathbf 1\{a\in\mathcal A_\ell\}}{n_\ell},\\
 c_*^2=\sum_{\ell=1}^L(1-1/n_\ell).
\end{gathered}
 \label{eq:mean-path}
\end{equation}

\paragraph{Reproducible Gaussian matrices.}
Embedding and recovery use the same 128-bit context key, derived from $c$ and $(b,k,r)$ using BLAKE2b keyed by $K$. The token $v$, selection count $n$, row, and column specify a counter. The Box--Muller transform maps two pseudorandom uniform samples to each Gaussian entry of $G_{c,v,n}$. This implementation approximates the independent Gaussian model of Section~\ref{sec:embedding}.

\subsection{Complete Message Recovery}
\label{app:receiver}
Algorithm~\ref{alg:receiver} reconstructs one initial matrix per distinct adjacent token pair (Figure~\ref{fig:pathmark}(b)). Stage~1 uses the sum of these matrices to shortlist complete messages. To limit the influence of editing noise, Stage~2 returns to the individual matrices and scores each pair's support for a candidate before aggregation.

\begin{algorithm}[!t]
\caption{PathMark message recovery by two-stage list decoding}
\label{alg:receiver}
\fontsize{10}{12.5}\selectfont\raggedright
\begin{algorithmic}[1]
\REQUIRE Received tokens $\widetilde x$, secret key $K$, message length $b$, parameters $k,r$, list size $1\le J\le 2^b$
\ENSURE Recovered message $\widehat m$, its score $I^*$, and the number $N$ of distinct adjacent token pairs
\item[] \textbf{Pair-level observations}
\STATE $\mathcal P\gets\{(\widetilde x_{t-1},\widetilde x_t):2\le t\le|\widetilde x|\}$, \quad $N\gets|\mathcal P|$ \COMMENT{Count each ordered pair once}
\STATE \textbf{if} $N=0$ \textbf{then return} (no message, no score, $0$)
\STATE Set $D,q,Q,L$ as in Algorithm~\ref{alg:sender} and obtain $B,c_*$ from Equation~\eqref{eq:mean-path}
\FOR{each $i=(c,v)\in\mathcal P$}
 \STATE Reconstruct $G_i\gets G_{c,v,0}$ from $K$ \COMMENT{Use the initial matrix even for repeated pairs}
 \STATE $o_i\gets\langle G_i,B\rangle_F$
\ENDFOR
\item[] \textbf{Stage~1: Candidate search}
\STATE $S\gets\sum_{i\in\mathcal P}G_i$ \COMMENT{Keep each $G_i$ for Stage~2}
\STATE Use list Viterbi search to find the $J$ valid paths with the highest scores $F_S(m')=\sum_{\ell=1}^L S_{\ell,a_\ell(m')}$
\STATE Read the first $D$ symbols $a_\ell(m')\bmod q$ of each path as $k$-bit groups to form the message list $\mathcal L_J$
\item[] \textbf{Stage~2: Message selection}
\FOR{each $m'\in\mathcal L_J$}
 \FOR{each $i\in\mathcal P$}
  \STATE $z_i(m')\gets\big(\sum_{\ell=1}^L(G_i)_{\ell,a_\ell(m')}-o_i\big)/c_*$
  \STATE $\ln P_i(m')\gets\ln\Phi(-z_i(m'))$ \COMMENT{Evaluate each pair before aggregation}
 \ENDFOR
 \STATE $I(m')\gets-\sum_{i\in\mathcal P}\ln P_i(m')$
\ENDFOR
\STATE $\widehat m\gets\argmax_{m'\in\mathcal L_J} I(m')$, \quad $I^*\gets I(\widehat m)$ \COMMENT{Break ties by a fixed rule}
\STATE \textbf{return} $(\widehat m,I^*,N)$
\end{algorithmic}
\end{algorithm}

\paragraph{Scoring candidate paths.}
Stage~1 can omit the offsets $o_i$ because their sum is constant across paths (Equation~\eqref{eq:linear}). Stage~2 subtracts each $o_i$ before applying $g(z)=-\ln\Phi(-z)$. Omitting these offsets can change the ranking because $g$ is nonlinear.

\subsection{Watermark Detection}
\label{app:watermark-detection}
Algorithm~\ref{alg:detection} evaluates a single tail probability using $I^*$ and $N$ from Algorithm~\ref{alg:receiver}. Since the observed pairs determine both the shortlist and the final selection, we correct for all $2^b$ messages (Appendix~\ref{app:fpr-proof}). This test requires no additional message search or empirical threshold calibration. We perform the correction and threshold comparison in log space for numerical stability.

\begin{algorithm}[H]
\caption{PathMark watermark detection after message selection}
\label{alg:detection}
\fontsize{10}{12.5}\selectfont\raggedright
\begin{algorithmic}[1]
\REQUIRE $I^*$ and $N$ from Algorithm~\ref{alg:receiver}, message length $b$, significance level $\alpha\in(0,1)$
\ENSURE Detection decision ($1$ if detected, $0$ otherwise) and corrected $p$-value $p_{\mathrm{det}}$
\STATE \textbf{if} $N=0$ \textbf{then return} $(0,1)$ \COMMENT{No adjacent pairs}
\STATE $H_N(I^*)\gets\Pr(\chi^2_{2N}\ge 2I^*)$ \COMMENT{Tail probability for a fixed message}
\STATE $p_{\mathrm{det}}\gets\min\{1,\,2^bH_N(I^*)\}$ \COMMENT{Account for both selection stages}
\STATE \textbf{return} $(\mathbf 1\{p_{\mathrm{det}}\le\alpha\},p_{\mathrm{det}})$
\end{algorithmic}
\end{algorithm}
\endgroup

\newpage
\section{Structured Encoding and Distribution Preservation}
\label{app:geometry}

\subsection{Mean Path Matrix and Message Direction}
\label{app:score}
\begingroup
Starting from the trellis edge indicators in Section~\ref{sec:structured-coding} \citep{kim2011joint}, we derive $B$ and $c_*$ for the zero-padded paths in Algorithm~\ref{alg:sender}.

\paragraph{Reachable transitions.}
The entry $C(m)_{\ell,a}$ equals one if the path for $m$ takes transition $a$ at step $\ell$ and zero otherwise. Its mean $B_{\ell,a}$ is therefore the fraction of messages that use this transition. We can compute this fraction by considering only the window $(d_{\ell-r},\ldots,d_\ell)$.

Zero padding fixes all positions outside $[1,D]$. Within the window, only the positions from $\max(1,\ell-r)$ through $\min(\ell,D)$ can vary. Counting both endpoints gives the number of message symbols
\[
 h_\ell=\min(\ell,D)-\max(1,\ell-r)+1.
\]
Under a uniform distribution over messages, each of these symbols independently takes one of $q$ equally likely values. Equation~\eqref{eq:state} assigns a different transition to each of the $q^{h_\ell}$ possible windows. Hence the reachable set $\mathcal A_\ell$ has size $n_\ell=q^{h_\ell}$. Each reachable transition has probability $1/n_\ell$ and every other transition has probability zero, giving row $\ell$ of $B$ in Equation~\eqref{eq:mean-path}.

\paragraph{Centering and normalization.}
For a token pair $i=(c,v)$ with initial matrix $G_i$, we can write
\[
\begin{aligned}
 \langle G_i,C(m)\rangle_F
 &=\langle G_i,B\rangle_F\\
 &\quad+\langle G_i,C(m)-B\rangle_F.
\end{aligned}
\]
During sampling, the first term can affect which token is selected because each candidate token has its own matrix. Once the pair is observed, the decoder uses the same matrix $G_i$ to score every message. The first term is then identical for all candidates. Centering removes this shared contribution.

To see why all centered paths have the same norm, consider row $\ell$. Every path selects a reachable transition, so its selected entry in $B$ is $1/n_\ell$. The squared norm of that row of $B$ is also $n_\ell(1/n_\ell)^2=1/n_\ell$. Summing over rows gives
\[
\begin{aligned}
 \langle C(m),B\rangle_F
 &=\sum_{\ell=1}^L B_{\ell,a_\ell(m)}\\
 &=\sum_{\ell=1}^L\frac{1}{n_\ell}=\|B\|_F^2.
\end{aligned}
\]
It follows that $\langle C(m)-B,B\rangle_F=0$. Thus $C(m)$ is the sum of two orthogonal components, $B$ and $C(m)-B$. Since each row of $C(m)$ has squared norm one, $\|C(m)\|_F^2=L$, and hence
\[
\begin{aligned}
 c_*^2&=\|C(m)-B\|_F^2=L-\|B\|_F^2\\
 &=\sum_{\ell=1}^L\left(1-\frac{1}{n_\ell}\right).
\end{aligned}
\]
Every window contains at least one message symbol, so $n_\ell\ge q\ge2$ and $0<c_*<\sqrt L$. Neither $B$ nor $c_*$ depends on $m$. For a fixed received text and key, Equation~\eqref{eq:linear} therefore subtracts the same offset from each additive path score and divides by the same positive constant. This preserves the Stage~1 ranking even though centering during sampling can change which pairs are observed.

\paragraph{Distance between message directions.}
Suppose the paths for $m$ and $m'$ differ at $d$ steps. Changing a single bit of $d_j$ changes exactly the windows ending at steps $j$ through $j+r$, so $d=r+1$ even at the message boundaries.

At each differing step, the paths select different columns. The corresponding row of $C(m)-C(m')$ contains one $+1$ and one $-1$. All other rows are zero, giving $\|C(m)-C(m')\|_F^2=2d$.

Subtracting $B$ from both matrices leaves their difference unchanged. Normalization then rescales this difference. Without centering, we divide by $\sqrt L$, giving a squared distance of $2d/L$. With centering, we divide by the smaller norm $c_*$. For the unit directions in Equation~\eqref{eq:direction},
\begin{equation}
\begin{aligned}
 &1-\langle U(m),U(m')\rangle_F\\
 &\quad=\tfrac12\|U(m)-U(m')\|_F^2\\
 &\quad=\frac{\|C(m)-C(m')\|_F^2}{2c_*^2}
 =\frac{d}{c_*^2}.
\end{aligned}
 \label{eq:separation}
\end{equation}
For distinct messages, $2d/c_*^2>2d/L$. Appendix~\ref{app:alignment} shows how this greater separation helps the decoder distinguish the embedded message from an incorrect one.
\par\endgroup

\subsection{Distribution Preservation}
\label{app:preservation}
\begingroup
\begin{proof}[Proof of Theorem~\ref{thm:distribution}]
Fix the prompt and message independently of $K$. ClockMark \citep[Theorem~1 and Appendix~B]{clockmark} establishes sequence-level distribution preservation for its countdown updates when all initial and renewal intervals are independent exponentials with rate one. Algorithm~\ref{alg:sender} uses the same updates. We verify that projecting onto the full path in Section~\ref{sec:embedding} supplies exactly these intervals.

Under the independent Gaussian model, $\langle G_{c,v,n},U(m)\rangle_F$ is a weighted sum of independent standard normals. Its mean is zero and its variance is $\|U(m)\|_F^2=1$ by Appendix~\ref{app:score}. Applying the standard normal CDF gives a uniform variable, so Equation~\eqref{eq:countdown} yields
\[
\begin{gathered}
 \Phi\bigl(\langle G_{c,v,n},U(m)\rangle_F\bigr)\sim\operatorname{Unif}(0,1),\\
 E_{c,v,n}=-\ln\Phi\bigl(\langle G_{c,v,n},U(m)\rangle_F\bigr)
 \sim\operatorname{Exp}(1).
\end{gathered}
\]
Distinct triples $(c,v,n)$ index independent matrices. When a pair is selected, its counter advances to a new index, so every renewal uses an independent interval.

Algorithm~\ref{alg:sender} draws $X_1\sim p_1$ independently of $K$. Each race then renews the selected countdown, saves the unused portions of the other active countdowns, and leaves inactive countdowns unchanged. ClockMark's result therefore applies even when a context recurs with different token probabilities. After averaging over $K$, each next token has distribution $p_t$ conditional on the generated prefix. The chain rule gives Equation~\eqref{eq:preservation}.
\end{proof}
\endgroup

\section{Analysis of Two-Stage List Decoding}
\label{app:recovery}

\subsection{Expected Support for the Embedded Message}
\label{app:alignment}\label{app:pair-score}
\begingroup
Theorem~\ref{thm:distribution} concerns the distribution averaged over keys. With the key, the decoder can reconstruct the initial countdown of an observed pair $(c,v)$ for each candidate message (Section~\ref{sec:recovery}). We consider the first visit to context $c$, when the countdown for the embedded message is the one used to sample $v$. Later visits may resume a partially consumed countdown.

\begin{proposition}[Support from a new context]
\label{prop:pair}
Under the independent Gaussian model, fix the embedded message $m$ and an incorrect message $m'$ independently of the key. Suppose $c$ is a new context and $0<p_t(v)<1$. Conditional on the prefix and $X_t=v$, the pair $(c,v)$ contributes more in expectation to both $F_S$ and $I$ for $m$ than for $m'$. Centering before normalization increases the probability that this pair scores $m$ above $m'$ in both stages.
\end{proposition}
\begin{proof}
Fix the prefix and write $p=p_t(v)$. Since $c$ is new, the matrix $G_{c,v,0}$ is independent of the prefix. Let $Y$ and $Y'$ be its projections onto the unit directions for $m$ and $m'$, respectively. With or without centering, these projections are jointly Gaussian with standard normal marginals. The independent entries of $G_{c,v,0}$ have unit variance. Thus the covariance of $Y$ and $Y'$ is the inner product of the two directions. It also equals their correlation $\rho$ since each projection has unit variance.

For paths differing at $d$ steps, Equation~\eqref{eq:separation} and the uncentered distance in Appendix~\ref{app:score} give
\[
\begin{aligned}
 \rho_{\mathrm{uncentered}}&=1-\frac{d}{L},\\
 \rho_{\mathrm{centered}}&=1-\frac{d}{c_*^2}<\rho_{\mathrm{uncentered}}.
\end{aligned}
\]
Before sampling, $Y$ and $Y'$ are equally likely to be larger by symmetry. Sampling breaks this symmetry because only $Y$ determines the countdown for $v$.

\paragraph{Selection of the next token.}
Let $\tau$ be the earliest completion time among the other tokens with positive probability. Their completion times are independent exponentials with rates summing to $1-p$. By the exponential race result of \citet[Lemma~7.6]{maddison2016poisson}, $\tau\sim\operatorname{Exp}(1-p)$ and $v$ wins the full race with probability $p$. Since the other tokens use separate matrices, $\tau$ is independent of $(Y,Y')$.

Fix $\tau$. By Equations~\eqref{eq:countdown} and~\eqref{eq:race}, token $v$ wins exactly when its projection exceeds a threshold,
\[
\begin{aligned}
 X_t=v&\;\Longleftrightarrow\;\frac{-\ln\Phi(Y)}{p}<\tau\\
 &\;\Longleftrightarrow\; Y>h,\quad h=\Phi^{-1}(e^{-p\tau}).
\end{aligned}
\]
The threshold is used only in the proof. The decoder never needs to compute it.

\paragraph{Expected support in each stage.}
By Equation~\eqref{eq:linear}, this pair contributes $c_*(Y-Y')$ to $F_S(m)-F_S(m')$ in Stage~1. Without centering, $\sqrt L$ replaces $c_*$. By Equation~\eqref{eq:independent}, its contribution to $I(m)-I(m')$ in Stage~2 is $g(Y)-g(Y')$. We can treat the two stages together by writing $f(z)=z$ or $f(z)=g(z)$. Both functions are strictly increasing. Their expectations exist because $Y$ and $Y'$ are standard normal before selection and $g(Y)$ and $g(Y')$ are unit exponentials.

Fix $\tau$. Selection requires $Y>h$ but places no such requirement on $Y'$. We split the event $Y>h$ into two cases. If both projections exceed $h$, interchanging $Y$ and $Y'$ preserves the event and the joint distribution but reverses the score difference. The contribution from this case averages to zero. If only $Y$ exceeds $h$, the embedded message receives a strictly higher score. Thus
\[
\begin{aligned}
 &\mathbb E[(f(Y)-f(Y'))\mathbf 1\{Y>h\}\mid\tau]\\
 &\;=\mathbb E[(f(Y)-f(Y'))\mathbf 1\{Y>h\ge Y'\}\mid\tau]>0.
\end{aligned}
\]
The event on the right has positive probability for every finite $h$. For $-1<\rho<1$, the joint density is positive everywhere. For $\rho=-1$, we have $Y'=-Y$ and it suffices that $Y>|h|$. Averaging over $\tau$ and dividing by $\Pr(X_t=v)=p$ proves the expected advantage in both stages.

\paragraph{Effect of centering.}
In both stages, the pair gives $m$ a higher score exactly when $Y>Y'$. To relate this event to token selection, let $W$ be the standardized difference between the two projections. Since $\operatorname{Var}(Y-Y')=2(1-\rho)$ and $\operatorname{Cov}(Y,Y-Y')=1-\rho$,
\[
\begin{aligned}
 W&=\frac{Y-Y'}{\sqrt{2(1-\rho)}},\\
 \operatorname{Corr}(Y,W)&=\frac{1-\rho}{\sqrt{2(1-\rho)}}=\sqrt{\frac{1-\rho}{2}}.
\end{aligned}
\]
Centering lowers $\rho$, the correlation between $Y$ and $Y'$. It therefore raises the correlation between $Y$, which determines whether $v$ is selected, and $W$, whose sign determines which message the pair favors.

The variables $Y$ and $W$ are jointly Gaussian with standard normal marginals. By the formula of \citet{plackett1954reduction}, differentiating the probability that both variables exceed fixed thresholds with respect to their correlation gives the joint density at those thresholds. This density is positive for correlations strictly between $-1$ and $1$. The joint probability therefore increases strictly with the correlation. The result extends to correlation one by continuity.

Conditional on $\tau$, the thresholds for $Y$ and $W$ are $h$ and zero, respectively. Thus centering increases the probability of selecting $v$ and favoring $m$ jointly. The probability of favoring $m$ given selection is
\[
\begin{aligned}
 &\Pr(Y>Y'\mid X_t=v)\\
 &\quad=\frac{\mathbb E_\tau\!\left[\Pr(Y>h,W>0\mid\tau)\right]}{p}.
\end{aligned}
\]
The distribution of $\tau$ and the probability $p$ are unchanged by centering. The joint probability in the numerator increases for every $\tau>0$, so the conditional probability increases as well.
\end{proof}

Proposition~\ref{prop:pair} compares two fixed messages for one sampled pair. Section~\ref{sec:analysis} tests how centering affects complete message recovery across an entire text.
\par\endgroup

\subsection{List Viterbi Search under the Additive Path Score}
\label{app:viterbi}
\begingroup
Stage~1 in Section~\ref{sec:recovery} shortlists complete messages by their total projections. Equation~\eqref{eq:linear} lets Algorithm~\ref{alg:receiver} rank the corresponding paths by $F_S$. The decoder computes the best path to each state once and reuses these scores to obtain all $J$ candidates.

\paragraph{Best path to each state.}
The Viterbi algorithm \citep[Section~III]{forney1973viterbi} keeps the best prefix, or partial path, reaching each state at each step. In our trellis, two prefixes reaching the same state share the last $r$ symbols. They admit the same continuations, and each continuation adds the same score to both prefixes under $F_S$. The better prefix therefore stays ahead.

Let $V_\ell(s)$ denote the largest score of any prefix reaching state $s$ after step $\ell$. Only state zero is reachable initially, so $V_0(0)=0$ and $V_0(s)=-\infty$ for $s\ne0$. The allowed symbols are $\mathcal D_\ell=\{0,\ldots,q-1\}$ for the first $D$ steps and $\mathcal D_\ell=\{0\}$ for the $r$ trailing zeros.

Appending an allowed symbol $d$ to state $s$ uses transition $qs+d$ and leads to state $(qs+d)\bmod Q$ by Equation~\eqref{eq:state}. The resulting recursion compares all transitions entering state $s'$ at step $\ell$,
\[
 V_\ell(s')=\max_{\substack{0\le s<Q,\ d\in\mathcal D_\ell\\(qs+d)\bmod Q=s'}}
 \big[V_{\ell-1}(s)+S_{\ell,qs+d}\big].
\]
A state with no reachable predecessor has score $-\infty$. At each reachable state, the decoder stores a transition attaining the maximum. All complete paths end at state zero, so $V_L(0)=\max_{m'}F_S(m')$. Following the stored transitions backward from this state recovers a highest-scoring complete path.

\paragraph{Enumerating the top $J$ paths.}
After editing, the embedded path may no longer rank first. We therefore use list Viterbi decoding \citep{seshadri1994list} to retrieve paths in decreasing order of $F_S$. To reuse the forward scores, we follow the backward search principle of \citet{soong1990trellis}. We group paths by a common suffix, the transitions from a specified state to the end. For a suffix $(a_{\ell+1},\ldots,a_L)$ starting at state $s$ after step $\ell$, the highest score among paths sharing that suffix is
\[
 V_\ell(s)+\sum_{j=\ell+1}^{L} S_{j,a_j}.
\]
The first term is the best prefix score at state $s$, and the second is the common suffix score. Every prefix reaching $s$ at step $\ell$ can be followed by this suffix, so joining it to the best stored prefix attains the displayed score.

We store groups in a priority queue ordered by their best complete scores. Initially, one group contains all paths and its suffix is empty. To obtain the next candidate, the decoder removes the highest-scoring group, outputs its best path and traces the chosen prefix backward from the start of the fixed suffix.

Each alternative incoming transition at a visited state defines a new suffix consisting of that transition and the rest of the output path. We insert one group for each such transition with a reachable predecessor.

Every remaining path in the original group differs from the output path at a unique first step during this backward traversal. It therefore belongs to exactly one new group. Inserting the new groups alongside those already in the queue restores the best remaining score at the top. Repeating the procedure returns the $J$ highest-scoring paths.

\paragraph{Enumeration cost.}
At each of the $L$ steps, at most $q$ transitions enter each of $Q$ states. Given $S$, building the table therefore takes $O(LqQ)$ time and $O(LQ)$ space. Each traceback examines at most $Lq$ transitions and creates at most $L(q-1)$ new groups. Over $J$ outputs, a binary heap uses $O(JLq\log(1+JLq))$ score comparisons. Explicitly storing a copy of each suffix costs up to $O(L)$ additional time per new group.
\par\endgroup

\subsection{The Additive Path Score and the Pair-Level Objective}
\label{app:bound}
\begingroup
The two stages in Section~\ref{sec:recovery} differ in when they combine observations. Stage~1 sums the matrices before scoring a path. In Stage~2, each projection $z_i(m')$ first sums contributions along the entire path. The decoder then applies $g(z)=-\ln\Phi(-z)$ separately to each projection and sums the results. This order of operations matters both for pruning paths and for ranking the shortlist.

The two arguments below use monotonicity and strict convexity of $g$. To apply a standard result for the normal distribution, write the derivative in terms of its density $\phi$,
\[
 g'(z)=\frac{\phi(z)}{\Phi(-z)}>0.
\]
The reciprocal $\Phi(-z)/\phi(z)$ is the standard normal Mills ratio, which decreases strictly on the real line \citep[p.~28]{baricz2012mills}. Thus $g'$ is positive and strictly increasing.

Positivity means that a larger projection always contributes a larger score. The increase in $g'$ gives strict convexity, so the same change in projection has a larger effect on the score when the starting projection is higher. This dependence on earlier contributions is what can change the order of two prefixes.

\subsubsection{Why Standard Viterbi Search Can Discard the Optimal Path}
\label{app:continuation}
The recursion in Appendix~\ref{app:viterbi} relies on a common continuation preserving the relative scores of two prefixes. Under $I$, a later transition can instead amplify the support from one token pair more than another. We show that the best prefix can then depend on observations at a later step.

Suppose $N\ge2$ and $D\ge r+2$. Consider two prefixes that start with 0 and 1, respectively, and then append $r$ zeros. At step $r+1$, both reach state zero because the state stores only the most recent $r$ symbols (Section~\ref{sec:structured-coding}). They now admit exactly the same continuations.

We construct two instances that agree through step $r+1$ and differ only at step $r+2$. In both instances, every optimal path passes through this shared state. We will show that the first instance requires the prefix starting with 0, while the second requires the prefix starting with 1.

Only two pairs have nonzero matrix entries. Each entry below gives $((G_1)_{\ell,a},(G_2)_{\ell,a})/c_*$ for transition $a$ at step $\ell$. All unspecified entries are zero.
\[
\begin{array}{@{}l@{\;}c@{\;}c@{}}
 & a=0 & a=1\\
 \text{Step }1\text{ in both instances} & (1,-1) & (-1,1)\\
 \text{Step }r+2\text{ in the first instance} & (1,0) & (-1,0)\\
 \text{Step }r+2\text{ in the second instance} & (0,1) & (0,-1)
\end{array}
\]
Transitions 0 and 1 are reachable at both steps, so the corresponding entries of $B$ are equal within each row (Appendix~\ref{app:score}). The opposite entries of $G_i$ therefore cancel in $o_i=\langle G_i,B\rangle_F$. Equation~\eqref{eq:projection} gives the two projections by adding the entries chosen along the path. All other pairs together contribute $(N-2)g(0)$ to every score.

In the first instance, transition 0 at step $r+2$ adds one to the first projection and leaves the second unchanged. Every other transition gives a smaller first projection and the same second projection. Since $g$ is increasing, both prefixes achieve their best scores by taking transition 0. The resulting projection pairs are $(2,-1)$ for initial symbol 0 and $(0,1)$ for initial symbol 1. By strict convexity, increasing a projection from 1 to 2 adds more to the score than increasing it from $-1$ to 0,
\[
\begin{gathered}
 g(2)-g(1)>g(0)-g(-1),\\
 \text{so}\quad g(2)+g(-1)>g(0)+g(1).
\end{gathered}
\]
Any other initial symbol contributes $(0,0)$ at the first step, so its score from these two pairs is at most $g(1)+g(0)$. Thus every optimal path starts with 0 and takes transition 0 at step $r+2$.

In the second instance, transition 0 increases the second projection. The two prefixes now give $(1,0)$ and $(-1,2)$, respectively. The same inequality shows that every optimum starts with 1 and again takes transition 0 at step $r+2$.

Transition 0 requires state zero after step $r+1$. A rule keeping one prefix at that state based only on the observations so far must make the same choice in both instances. It therefore discards every optimal path in at least one of them.

\subsubsection{Candidate Ranking by a Lower Bound on the Pair-Level Objective}
\label{app:jensen}
Stage~1 can efficiently maximize the sum of the projections. To relate that sum to the final score in Equation~\eqref{eq:independent}, fix a candidate $m'$ and take $N>0$. Since $g$ is convex, Jensen's inequality gives a lower bound on the average of the transformed projections. Multiplying by $N$ and substituting Equation~\eqref{eq:linear} yields
\[
\begin{aligned}
 I(m')&=\sum_{i\in\mathcal P}g(z_i(m'))\\
 &\ge N g\!\left(\frac{\sum_{i\in\mathcal P} z_i(m')}{N}\right)\\
 &=N g\!\left(\frac{F_S(m')-\langle S,B\rangle_F}{N c_*}\right).
\end{aligned}
\]
For fixed text and key, $N$, $c_*$ and $\langle S,B\rangle_F$ are the same for every candidate. The right-hand side is therefore a strictly increasing function of $F_S(m')$. Stage~1 ranks messages in exactly the same order as this lower bound and returns the $J$ messages with the highest bounds.

Strict convexity gives equality exactly when all projections for a candidate are equal. Two candidates with the same total projection receive the same bound, yet their final scores can differ because the support is distributed differently across pairs. Stage~2 uses these individual projections to choose among the shortlisted messages.
\par\endgroup

\section{Watermark Detection After Message Selection}
\label{app:detection-theory}

\subsection{Null Distribution for a Fixed Message}
\label{app:fixed}
\begingroup
We first derive Equation~\eqref{eq:fixed-chi} for a message $m'$ fixed independently of the key. Throughout this section we condition on the received text $\widetilde x$. Under $H_0$, this fixes the set of distinct pairs $\mathcal P$ without changing the distribution of $K$.

Suppose $N>0$. Distinct pairs index independent matrices $G_{c,v,0}$ under the Gaussian model of Section~\ref{sec:embedding}, even if they share a token. Repeated occurrences of a pair reuse one matrix, so Algorithm~\ref{alg:receiver} counts each pair only once.

Since $U(m')$ has unit norm, the projections $z_i(m')$ are independent standard normals. Each initial countdown thus has the unit exponential distribution (Appendix~\ref{app:preservation}). Applying the exponential CDF in Equation~\eqref{eq:pair} gives
\[
\begin{aligned}
 P_i(m')&=1-e^{-E_i(m')}\\
 &=\Phi(-z_i(m'))\sim\operatorname{Unif}(0,1).
\end{aligned}
\]
Each $P_i(m')$ uses a separate matrix, so these uniform $p$-values are independent. Applying Fisher's combination test \citep{fisher1932statistical} to Equation~\eqref{eq:independent} gives
\[
 2I(m')=-2\sum_{i\in\mathcal P}\ln P_i(m')\sim\chi^2_{2N}.
\]
Thus $H_N(u)=\Pr(\chi^2_{2N}\ge 2u)$ is the probability of a score at least $u$ under $H_0$. By continuity, $H_N(I(m'))$ is uniform on $(0,1)$. A threshold of $\alpha$ on this $p$-value gives a false-positive rate of exactly $\alpha$ for a fixed message.
\par\endgroup

\subsection{False-Positive Rate Control After Message Selection}
\label{app:fpr-proof}
\begingroup
\paragraph{Why correcting for $J$ alone can fail.}
A union bound over $J$ candidates would suffice for a list fixed independently of the key. In Section~\ref{sec:recovery}, Stage~1 builds the list from the observations used in Stage~2. Even when $J=1$, the sole candidate has already been selected for its high total projection.

For $N>0$ and $J=1$, write each projection as the mean over pairs plus a deviation, $z_i(m')=\bar z(m')+\delta_i(m')$, where
\[
\begin{aligned}
 \bar z(m')&=\frac{1}{N}\sum_{i\in\mathcal P}z_i(m')\\
 &=\langle S/N,U(m')\rangle_F,\\
 \delta_i(m')&=z_i(m')-\bar z(m').
\end{aligned}
\]
Stage~1 maximizes $\bar z(m')$ by Equation~\eqref{eq:linear}. This selection leaves the distribution of the deviations unchanged.

For each fixed message, the deviations are obtained by subtracting the sample mean from $N$ independent standard normals. Their joint distribution is therefore the same for all messages. Moreover, every $z_i(m')$ has the same covariance with any given entry of $S=\sum_jG_j$ because the matrices contribute symmetrically. Subtracting $\bar z(m')$ cancels this covariance. The deviations and $S$ are jointly Gaussian, so the vector of deviations is independent of $S$.

Conditioning on $S$ fixes $\widehat m$ when $J=1$. We can therefore compare the two conditional score distributions using a common draw $(\delta_i)_i$ of the deviations. Since $\bar z(\widehat m)\ge\bar z(m')$ and $g$ is strictly increasing,
\[
\begin{aligned}
 &\sum_i g\bigl(\bar z(\widehat m)+\delta_i\bigr)\\
 &\quad\ge\sum_i g\bigl(\bar z(m')+\delta_i\bigr).
\end{aligned}
\]
The left side has the conditional distribution of $I^*$ and the right side that of $I(m')$. The inequality is strict whenever $\bar z(\widehat m)>\bar z(m')$. This occurs with positive probability because for any other fixed message $m''$, the difference $\bar z(m'')-\bar z(m')$ is centered Gaussian with variance $\|U(m'')-U(m')\|_F^2/N>0$ by Equation~\eqref{eq:separation}.

Averaging over $S$ gives $\Pr_K(I^*\ge u\mid\widetilde x)\ge H_N(u)$ for every threshold $u$, with strict inequality for some $u$. For such a threshold, the actual false-positive rate exceeds the nominal level $H_N(u)$. Correcting by the list size leaves the test unchanged when $J=1$.

\newpage
\begin{proof}[Proof of Theorem~\ref{thm:fpr}]
If $N=0$, Algorithm~\ref{alg:detection} returns $p_{\mathrm{det}}=1$, so the test never rejects. For $N>0$, we apply a union bound over all possible messages, as in MOSAIC \citep[Theorem~3]{agrawal2026mosaic}. MOSAIC uses a binomial tail for each fixed message. For the pair-level objective in PathMark, Appendix~\ref{app:fixed} gives the corresponding chi-square tail $H_N$.

For every key, $\widehat m\in\mathcal L_J\subseteq\{0,1\}^b$. The outer set is fixed even though both $\mathcal L_J$ and $\widehat m$ depend on the key.

For $\alpha\in(0,1)$, rejection under Equation~\eqref{eq:pvalue} requires $H_N(I(\widehat m))\le\alpha/2^b$. Hence at least one of the $2^b$ fixed messages must meet this threshold. Each fixed message meets it with probability $\alpha/2^b$. The union bound gives
\[
\begin{aligned}
 &\Pr_K(p_{\mathrm{det}}\le\alpha\mid\widetilde x)\\
 &\le\sum_{m'\in\{0,1\}^b}
 \Pr_K\!\left(H_N(I(m'))\le\frac{\alpha}{2^b}\,\middle|\,\widetilde x\right)\\
 &=2^b\frac{\alpha}{2^b}=\alpha .
\end{aligned}
\]
This bound holds for every $J$, even when the scores of different messages are correlated.
\end{proof}

\paragraph{Evaluating the test.}
The factor $2^b$ accounts for both selection stages. Algorithm~\ref{alg:detection} evaluates $H_N$ only once, at the score $I^*$ from Algorithm~\ref{alg:receiver}. Appendix~\ref{app:analysis} evaluates this test at a prespecified level $\alpha$ without estimating a threshold from unwatermarked texts.
\par\endgroup

\section{Experimental Protocol}
\label{app:evaluation}
\raggedbottom

\subsection{Experimental Setup}
\label{app:settings}
\label{app:detection-evaluation}
\paragraph{Models and Datasets.}
We generate text with Gemma 2 9B Base~\citep{gemmateam2024gemma2improvingopen} and Llama 3 8B Base~\citep{grattafiori2024llama3} on LFQA~\citep{krishna2023dipper,yoo2024mpac} and C4-RealNewsLike~\citep{JMLR:v21:20-074}. We run all experiments in PyTorch~\citep{NEURIPS2019_bdbca288} on four NVIDIA A40 GPUs. For each model, dataset, and message length (32 or 64 bits), each method generates 500 texts of 200 tokens at temperature 1 with top-$k=128$ and top-$p=1$.

\paragraph{Baselines and Configuration.}
The 16 baselines are BalanceMarking~\citep{wang2024codable}, BiMark~\citep{feng2025bimark}, CredID~\citep{jiang2026credid}, MOSAIC~\citep{agrawal2026mosaic}, MPAC~\citep{yoo2024mpac}, PURA~\citep{wang2026pura}, QuantileMark~\citep{zhu2026quantilemark}, RSBH~\citep{qu2025robust}, StealthInk~\citep{jiang2025stealthink}, WaterMod~\citep{park2026watermod}, WeaveMark~\citep{park2026weavemark}, XMark~\citep{xu2026xmark}, MC$^2$Mark~\citep{cui2026mc2mark}, MirrorMark~\citep{jiang2026mirrormark}, EBEW~\citep{gloaguen2026everybit}, and ClockMark~\citep{clockmark}. We use the same prompts, messages, and sampling seeds across methods. PathMark uses $k=2$, $r=4$, and $J=512$ for both message lengths and all editing conditions.

\paragraph{Evaluation Metrics.}
We measure text quality by mean perplexity (PPL) under Pythia-1.4B-deduped~\citep{pmlr-v202-biderman23a}. Exact-message recovery rate (EMR) is the percentage of watermarked texts for which all message bits are recovered correctly, regardless of detection. We report the area under the ROC curve (AUC) and the highest true positive rate (TPR) at a false positive rate (FPR) below 1\%. Each ROC comparison in Tables~\ref{tab:clean} and~\ref{tab:editing} uses 500 watermarked texts and 5,000 unwatermarked texts. Appendix~\ref{app:analysis} evaluates the theoretical test in Section~\ref{sec:detection}.

\subsection{Baseline Configurations}
\label{app:baseline-config}

\begin{table}[H]
\captionsetup{skip=6pt}
\renewcommand{\arraystretch}{1.07}
\centering\footnotesize
\setlength{\tabcolsep}{2pt}
\begin{tabular*}{\columnwidth}{@{\extracolsep{\fill}}lp{0.69\columnwidth}@{}}
\toprule
Method & Embedding Setting \\
\midrule
BalanceMarking & $\delta=1.5$, 8-bit segments \\
BiMark & $\delta=1$, 10 layers \\
CredID & $\delta=1.5$, 8-bit segments \\
MOSAIC & $\delta=1.5$ \\
MPAC & $\delta=2$, radix 4 \\
PURA & SPC(5,4) coding \\
QuantileMark & $m=2$ \\
RSBH & $\delta=1$ \\
StealthInk & $m=1$ \\
WaterMod & $\delta=2.5$ \\
WeaveMark & $\delta=1$, 8 message + 2 detection layers \\
XMark & $\delta=2$ \\
MC$^2$Mark & 10 layers, segment size 8 \\
MirrorMark & 30 layers, symbol size 2, CABS \\
EBEW & $\epsilon=0.05$ \\
ClockMark & DualRM64, Golay144 \\
\bottomrule
\end{tabular*}
\caption{Embedding settings for the 16 baselines. $\delta$ and $m$ follow each method's notation. SPC(5,4) encodes four data bits with one parity bit.}
\label{tab:configs}
\end{table}

\subsection{Editing Attacks}
\label{app:attacks}
We use the same editing procedures and random seeds across methods.

\paragraph{Random Deletion.}
We uniformly sample 10\%, 30\%, or 50\% of token positions without replacement and remove the selected tokens, preserving the order of the remaining tokens.

\paragraph{Substitution.}
We adapt the substitution procedure of \citet{park2026weavemark}. We use BERT to propose replacements for eligible words and prefer WordNet synonyms when available. We set substitution budgets of 10\%, 30\%, and 50\%, weighting each word by its length in tokens.

\paragraph{Paraphrasing.}
We use DIPPER-XXL~\citep{krishna2023dipper} with lexical and order diversity both set to 20. We rewrite three sentences at a time, conditioning each rewrite on the preceding paraphrased text.

\section{Additional Experimental Results}
\label{app:full-results}
We extend Tables~\ref{tab:clean} and~\ref{tab:editing} to both models and datasets using the protocol in Appendix~\ref{app:settings}.

\subsection{Text Quality, Complete Message Recovery, and Detection}
\label{app:clean-results}
\method{} achieves the highest EMR in all eight unedited settings (Tables~\ref{tab:clean}, \ref{tab:full-gemma_base-C4}, \ref{tab:full-llama_base-C4}, and~\ref{tab:full-llama_base-LFQA}). At a fixed text length of 200 tokens, doubling the message length from 32 to 64 bits reduces \method{}'s EMR by only 2.00--3.40 percentage points. Over the same four comparisons, the best baseline EMR drops by 14.20--24.20 points. As a result, \method{}'s lead over the strongest baseline widens from 0.20--1.20 percentage points at 32 bits to 12.80--22.40 points at 64 bits. Across the four model and dataset combinations, \method{} correctly recovers all 64 bits in 96.20--98.00\% of texts.

Across all eight settings, \method{}'s mean PPL stays within 0.33 of the corresponding unwatermarked baseline. Detection remains near-perfect, with AUC ranging from 99.35\% to 100.00\% and TPR from 98.40\% to 100.00\%. Similar detection rates can nevertheless mask substantial differences in complete message recovery. For 64-bit messages on LFQA, the TPRs of \method{} and ClockMark differ by at most one percentage point, yet \method{} leads in EMR by 15.80 points with Gemma and 12.80 points with Llama (Tables~\ref{tab:clean} and~\ref{tab:full-llama_base-LFQA}).

\subsection{Robustness to Text Editing}
\label{app:editing-results}
For 32-bit messages, \method{} achieves the highest EMR under all seven editing conditions across both models and datasets (Tables~\ref{tab:robust-gemma_base-C4}, \ref{tab:robust-gemma_base-LFQA}, \ref{tab:robust-llama_base-C4}, and~\ref{tab:robust-llama_base-LFQA}). ClockMark leads the baselines in all 28 comparisons. For Gemma on LFQA, Table~\ref{tab:robust-gemma_base-LFQA} extends Table~\ref{tab:editing} to include 50\% random deletion and 50\% substitution.

\begingroup
\setlength{\intextsep}{6pt plus 1pt minus 1pt}
\begin{table*}[p]
\captionsetup{skip=6pt}
\renewcommand{\arraystretch}{0.89}
\centering\fontsize{8}{9.3}\selectfont
\def\settingtablebody{
\toprule
\multicolumn{1}{@{}c}{\multirow[c]{2}{*}[-\dimexpr(\aboverulesep+\belowrulesep+\cmidrulewidth)/2\relax]{Method}} & \multicolumn{4}{c}{\textbf{32 bits}} & \multicolumn{4}{c}{\textbf{64 bits}} \\
\cmidrule(lr){2-5}\cmidrule(lr){6-9}
 & PPL$\downarrow$ & EMR$\uparrow$ & AUC$\uparrow$ & TPR$\uparrow$ & PPL$\downarrow$ & EMR$\uparrow$ & AUC$\uparrow$ & TPR$\uparrow$ \\
\midrule
NoWM & 12.47 & -- & -- & -- & 12.47 & -- & -- & -- \\
\midrule
BalanceMarking & 13.84 & 1.80 & -- & -- & 13.68 & 0.00 & -- & -- \\
CredID & 13.98 & 2.40 & -- & -- & 14.03 & 0.00 & -- & -- \\
PURA & 12.79 & 0.00 & -- & -- & 12.69 & 0.00 & -- & -- \\
RSBH & 13.20 & 0.00 & -- & -- & 13.78 & 0.00 & -- & -- \\
WaterMod & 18.73 & 7.20 & -- & -- & 18.47 & 0.00 & -- & -- \\
MC$^2$Mark & 12.12 & 71.60 & -- & -- & 12.21 & 8.60 & -- & -- \\
\midrule
BiMark & 12.74 & 28.00 & \textbf{100.00} & \textbf{100.00} & 12.64 & 0.00 & \textbf{100.00} & \textbf{100.00} \\
MOSAIC & 14.36 & 4.00 & 54.08 & 8.60 & 14.79 & 0.00 & 49.99 & 0.00 \\
MPAC & 15.86 & 8.80 & 99.93 & 97.80 & 15.99 & 0.00 & 99.45 & 95.00 \\
QuantileMark & 12.81 & 0.00 & 48.34 & 0.60 & 12.73 & 0.00 & 50.43 & 0.40 \\
StealthInk & 12.40 & 3.60 & 99.25 & 92.00 & 12.98 & 0.00 & 98.24 & 78.80 \\
WeaveMark & 12.55 & 93.80 & 99.98 & 99.80 & 12.63 & 23.40 & 99.98 & 99.40 \\
XMark & 15.69 & 5.60 & 99.52 & 91.60 & 15.23 & 0.00 & 97.57 & 75.40 \\
MirrorMark & 12.59 & 19.20 & 99.94 & 99.40 & 12.72 & 0.00 & 99.95 & 99.40 \\
EBEW & 12.97 & 98.40 & 99.91 & 99.60 & 12.48 & 75.60 & 99.82 & 99.60 \\
ClockMark & 12.36 & 99.80 & \textbf{100.00} & \textbf{100.00} & 12.55 & 74.40 & 100.00 & 99.80 \\
\midrule
\method{} & 12.56 & \textbf{100.00} & \textbf{100.00} & \textbf{100.00} & 12.55 & \textbf{98.00} & 100.00 & \textbf{100.00} \\
\bottomrule
}
\setlength{\tabcolsep}{0pt}
\sbox{0}{\begin{tabular}{@{}lrrrrrrrr@{}}\settingtablebody\end{tabular}}
\setlength{\tabcolsep}{\dimexpr(\textwidth-\wd0)/16\relax}
\begin{tabular}{@{}lrrrrrrrr@{}}\settingtablebody\end{tabular}
\caption{Unedited text from Gemma 2 9B Base on C4. PPL denotes mean perplexity. NoWM is the unwatermarked baseline. Exact-message recovery rate (EMR), area under the ROC curve (AUC), and true positive rate (TPR) at a target false positive rate (FPR) of 1\% are percentages. Bold marks the best EMR, AUC, and TPR before rounding. Dashes indicate unavailable or inapplicable results.}
\label{tab:full-gemma_base-C4}
\end{table*}

\begin{table*}[p]
\captionsetup{skip=6pt}
\renewcommand{\arraystretch}{0.89}
\centering\fontsize{8}{9.3}\selectfont
\setlength{\tabcolsep}{1pt}
\begin{tabular*}{\linewidth}{@{\extracolsep{\fill}}lrrrrrrrrr@{}}
\toprule
\multicolumn{1}{@{}c}{\multirow[c]{2}{*}[-\dimexpr(\aboverulesep+\belowrulesep+\cmidrulewidth)/2\relax]{Method}} & \multicolumn{3}{c}{\textbf{Deletion 10\%}} & \multicolumn{3}{c}{\textbf{Deletion 30\%}} & \multicolumn{3}{c}{\textbf{Deletion 50\%}} \\
\cmidrule(lr){2-4}\cmidrule(lr){5-7}\cmidrule(lr){8-10}
 & EMR$\uparrow$ & AUC$\uparrow$ & TPR$\uparrow$ & EMR$\uparrow$ & AUC$\uparrow$ & TPR$\uparrow$ & EMR$\uparrow$ & AUC$\uparrow$ & TPR$\uparrow$ \\
\midrule
BalanceMarking & 0.00 & -- & -- & 0.00 & -- & -- & 0.00 & -- & -- \\
CredID & 0.20 & -- & -- & 0.00 & -- & -- & 0.00 & -- & -- \\
PURA & 0.00 & -- & -- & 0.00 & -- & -- & 0.00 & -- & -- \\
RSBH & 0.20 & -- & -- & 0.00 & -- & -- & 0.00 & -- & -- \\
WaterMod & 0.00 & -- & -- & 0.00 & -- & -- & 0.00 & -- & -- \\
MC$^2$Mark & 12.20 & -- & -- & 0.00 & -- & -- & 0.00 & -- & -- \\
\midrule
BiMark & 4.40 & 99.99 & 99.80 & 0.00 & 97.55 & 76.00 & 0.00 & 70.33 & 10.60 \\
MOSAIC & 0.00 & 50.27 & 1.00 & 0.00 & 49.97 & 0.40 & 0.00 & 50.17 & 0.80 \\
MPAC & 2.60 & 99.56 & 94.00 & 0.20 & 95.95 & 60.20 & 0.00 & 80.09 & 12.40 \\
QuantileMark & 0.00 & 50.40 & 1.40 & 0.00 & 50.09 & 1.00 & 0.00 & 51.08 & 1.40 \\
StealthInk & 0.00 & 92.34 & 40.80 & 0.00 & 58.11 & 2.20 & 0.00 & 46.22 & 0.80 \\
WeaveMark & 62.20 & 99.82 & 95.20 & 1.60 & 94.06 & 49.00 & 0.00 & 74.84 & 8.60 \\
XMark & 0.40 & 94.81 & 50.40 & 0.00 & 67.96 & 5.60 & 0.00 & 52.20 & 2.20 \\
MirrorMark & 0.00 & 88.57 & 30.80 & 0.00 & 61.86 & 2.60 & 0.00 & 53.26 & 0.80 \\
EBEW & 53.60 & 99.85 & 99.00 & 0.00 & 76.11 & 13.60 & 0.00 & 52.52 & 1.20 \\
ClockMark & 98.20 & \textbf{100.00} & \textbf{100.00} & 68.20 & \textbf{99.90} & \textbf{98.60} & 7.00 & \textbf{91.87} & \textbf{46.80} \\
\midrule
\method{} & \textbf{99.80} & 99.99 & 99.80 & \textbf{93.80} & 99.45 & 96.40 & \textbf{30.20} & 78.75 & 37.20 \\
\bottomrule
\end{tabular*}

\par\medskip

\centering\fontsize{8}{9.3}\selectfont
\setlength{\tabcolsep}{1pt}
\begin{tabular*}{\linewidth}{@{\extracolsep{\fill}}lrrrrrrrrrrrr@{}}
\toprule
\multicolumn{1}{@{}c}{\multirow[c]{2}{*}[-\dimexpr(\aboverulesep+\belowrulesep+\cmidrulewidth)/2\relax]{Method}} & \multicolumn{3}{c}{\textbf{Substitution 10\%}} & \multicolumn{3}{c}{\textbf{Substitution 30\%}} & \multicolumn{3}{c}{\textbf{Substitution 50\%}} & \multicolumn{3}{c}{\textbf{Paraphrasing}} \\
\cmidrule(lr){2-4}\cmidrule(lr){5-7}\cmidrule(lr){8-10}\cmidrule(lr){11-13}
 & EMR$\uparrow$ & AUC$\uparrow$ & TPR$\uparrow$ & EMR$\uparrow$ & AUC$\uparrow$ & TPR$\uparrow$ & EMR$\uparrow$ & AUC$\uparrow$ & TPR$\uparrow$ & EMR$\uparrow$ & AUC$\uparrow$ & TPR$\uparrow$ \\
\midrule
BalanceMarking & 0.00 & -- & -- & 0.00 & -- & -- & 0.00 & -- & -- & 0.00 & -- & -- \\
CredID & 0.00 & -- & -- & 0.00 & -- & -- & 0.00 & -- & -- & 0.00 & -- & -- \\
PURA & 0.00 & -- & -- & 0.00 & -- & -- & 0.00 & -- & -- & 0.00 & -- & -- \\
RSBH & 0.00 & -- & -- & 0.00 & -- & -- & 0.00 & -- & -- & 0.00 & -- & -- \\
WaterMod & 0.00 & -- & -- & 0.00 & -- & -- & 0.00 & -- & -- & 0.00 & -- & -- \\
MC$^2$Mark & 0.80 & -- & -- & 0.00 & -- & -- & 0.00 & -- & -- & 0.20 & -- & -- \\
\midrule
BiMark & 0.60 & 99.88 & 98.20 & 0.00 & 82.48 & 23.80 & 0.00 & 61.63 & 4.40 & 0.00 & 89.64 & 56.20 \\
MOSAIC & 0.00 & 50.07 & 0.60 & 0.00 & 50.17 & 0.80 & 0.00 & 50.17 & 0.80 & 0.00 & 49.97 & 0.40 \\
MPAC & 1.00 & 96.77 & 74.00 & 0.00 & 75.95 & 16.60 & 0.00 & 58.92 & 3.60 & 0.00 & 82.29 & 25.80 \\
QuantileMark & 0.00 & 52.19 & 0.20 & 0.00 & 49.23 & 1.80 & 0.00 & 48.01 & 0.60 & 0.00 & 48.72 & 0.60 \\
StealthInk & 0.00 & 77.85 & 13.80 & 0.00 & 54.17 & 1.60 & 0.00 & 54.24 & 1.60 & 0.00 & 59.92 & 4.00 \\
WeaveMark & 22.60 & 98.64 & 80.80 & 0.00 & 82.41 & 13.20 & 0.00 & 65.23 & 3.80 & 1.40 & 90.23 & 38.00 \\
XMark & 0.20 & 84.19 & 21.00 & 0.00 & 56.55 & 1.20 & 0.00 & 50.68 & 0.40 & 0.00 & 64.57 & 6.00 \\
MirrorMark & 0.00 & 79.75 & 11.60 & 0.00 & 54.10 & 2.40 & 0.00 & 51.67 & 1.80 & 0.00 & 64.95 & 3.60 \\
EBEW & 7.40 & 97.82 & 83.20 & 0.00 & 58.49 & 3.00 & 0.00 & 53.25 & 1.20 & 0.80 & 77.17 & 26.00 \\
ClockMark & 88.60 & \textbf{99.98} & \textbf{99.60} & 4.60 & \textbf{91.92} & \textbf{48.80} & 0.20 & \textbf{68.31} & \textbf{8.80} & 28.00 & \textbf{95.08} & \textbf{74.40} \\
\midrule
\method{} & \textbf{99.00} & 99.67 & 98.80 & \textbf{37.40} & 82.81 & 40.00 & \textbf{1.00} & 55.49 & 3.00 & \textbf{65.00} & 90.23 & 68.20 \\
\bottomrule
\end{tabular*}
\caption{Robustness to editing on C4 with Gemma 2 9B Base and 32-bit messages. Exact-message recovery rate (EMR), area under the ROC curve (AUC), and true positive rate (TPR) at a target false positive rate (FPR) of 1\% are percentages. Bold marks the best EMR, AUC, and TPR before rounding. Dashes indicate unavailable or inapplicable results.}
\label{tab:robust-gemma_base-C4}
\end{table*}

Across the four settings, \method{} recovers 93.80--95.20\% of messages after 30\% random deletion, with AUC above 98.80\% and TPR of at least 95.80\%. With half the tokens deleted, \method{} still recovers 30.20--48.00\% of messages, more than four times as many as ClockMark in each setting.

At each edit level, substitution reduces \method{}'s EMR more than random deletion. As the substitution budget increases from 10\% to 30\%, \method{}'s EMR lead over ClockMark widens from 7.00--12.60 to 32.80--45.20 percentage points. At 50\% substitution, \method{} retains the highest EMR in all four settings, although recovery rates fall below 10\% for all methods.

After DIPPER paraphrasing, \method{} more than doubles ClockMark's EMR in all four settings. On C4, the gains are 37.00 percentage points with Gemma and 33.00 points with Llama (Tables~\ref{tab:robust-gemma_base-C4} and~\ref{tab:robust-llama_base-C4}). On LFQA with Gemma, \method{} recovers 72.60\% of messages, outperforming ClockMark (35.40\%) by 37.20 percentage points (Table~\ref{tab:robust-gemma_base-LFQA}). With Llama on the same dataset, the gain reaches 36.40 points (Table~\ref{tab:robust-llama_base-LFQA}). The corresponding TPR gains on LFQA are 1.40 and 0.80 points, respectively. This gap in EMR matters for source tracing, which requires recovering the entire identifier.

\begin{table*}[p]
\captionsetup{skip=6pt}
\renewcommand{\arraystretch}{1.02}
\centering\fontsize{9}{10.5}\selectfont
\setlength{\tabcolsep}{1pt}
\begin{tabular*}{\linewidth}{@{\extracolsep{\fill}}lrrrrrrrrr@{}}
\toprule
\multicolumn{1}{@{}c}{\multirow[c]{2}{*}[-\dimexpr(\aboverulesep+\belowrulesep+\cmidrulewidth)/2\relax]{Method}} & \multicolumn{3}{c}{\textbf{Deletion 10\%}} & \multicolumn{3}{c}{\textbf{Deletion 30\%}} & \multicolumn{3}{c}{\textbf{Deletion 50\%}} \\
\cmidrule(lr){2-4}\cmidrule(lr){5-7}\cmidrule(lr){8-10}
 & EMR$\uparrow$ & AUC$\uparrow$ & TPR$\uparrow$ & EMR$\uparrow$ & AUC$\uparrow$ & TPR$\uparrow$ & EMR$\uparrow$ & AUC$\uparrow$ & TPR$\uparrow$ \\
\midrule
BalanceMarking & 0.00 & -- & -- & 0.00 & -- & -- & 0.00 & -- & -- \\
CredID & 0.00 & -- & -- & 0.00 & -- & -- & 0.00 & -- & -- \\
PURA & 0.00 & -- & -- & 0.00 & -- & -- & 0.00 & -- & -- \\
RSBH & 0.00 & -- & -- & 0.00 & -- & -- & 0.00 & -- & -- \\
WaterMod & 0.00 & -- & -- & 0.00 & -- & -- & 0.00 & -- & -- \\
MC$^2$Mark & 16.00 & -- & -- & 0.00 & -- & -- & 0.00 & -- & -- \\
\midrule
BiMark & 6.00 & \textbf{99.90} & 98.40 & 0.00 & 97.02 & 81.00 & 0.00 & 76.15 & 11.20 \\
MOSAIC & 0.40 & 50.67 & 2.00 & 0.00 & 50.07 & 0.80 & 0.00 & 49.97 & 0.60 \\
MPAC & 7.60 & 99.58 & 96.20 & 0.20 & 95.83 & 66.60 & 0.00 & 82.24 & 21.00 \\
QuantileMark & 0.00 & 49.07 & 0.60 & 0.00 & 48.35 & 1.40 & 0.00 & 52.20 & 1.80 \\
StealthInk & 0.00 & 92.95 & 42.40 & 0.00 & 59.61 & 1.60 & 0.00 & 48.21 & 0.60 \\
WeaveMark & 72.00 & 99.88 & 97.20 & 2.20 & 95.75 & 59.60 & 0.00 & 76.30 & 9.60 \\
XMark & 0.80 & 96.15 & 66.60 & 0.00 & 71.93 & 6.20 & 0.00 & 53.40 & 1.40 \\
MirrorMark & 0.00 & 88.58 & 31.60 & 0.00 & 62.82 & 2.60 & 0.00 & 54.67 & 1.80 \\
EBEW & 63.20 & 99.80 & 98.00 & 0.00 & 78.82 & 17.80 & 0.00 & 52.22 & 2.20 \\
ClockMark & 96.00 & 99.87 & \textbf{99.40} & 69.60 & \textbf{99.71} & 95.80 & 6.40 & \textbf{93.46} & \textbf{53.60} \\
\midrule
\method{} & \textbf{99.00} & 99.86 & \textbf{99.40} & \textbf{95.20} & 98.84 & \textbf{96.80} & \textbf{41.00} & 81.88 & 46.20 \\
\bottomrule
\end{tabular*}

\par\medskip

\centering\fontsize{9}{10.5}\selectfont
\setlength{\tabcolsep}{1pt}
\begin{tabular*}{\linewidth}{@{\extracolsep{\fill}}lrrrrrrrrrrrr@{}}
\toprule
\multicolumn{1}{@{}c}{\multirow[c]{2}{*}[-\dimexpr(\aboverulesep+\belowrulesep+\cmidrulewidth)/2\relax]{Method}} & \multicolumn{3}{c}{\textbf{Substitution 10\%}} & \multicolumn{3}{c}{\textbf{Substitution 30\%}} & \multicolumn{3}{c}{\textbf{Substitution 50\%}} & \multicolumn{3}{c}{\textbf{Paraphrasing}} \\
\cmidrule(lr){2-4}\cmidrule(lr){5-7}\cmidrule(lr){8-10}\cmidrule(lr){11-13}
 & EMR$\uparrow$ & AUC$\uparrow$ & TPR$\uparrow$ & EMR$\uparrow$ & AUC$\uparrow$ & TPR$\uparrow$ & EMR$\uparrow$ & AUC$\uparrow$ & TPR$\uparrow$ & EMR$\uparrow$ & AUC$\uparrow$ & TPR$\uparrow$ \\
\midrule
BalanceMarking & 0.00 & -- & -- & 0.00 & -- & -- & 0.00 & -- & -- & 0.00 & -- & -- \\
CredID & 0.00 & -- & -- & 0.00 & -- & -- & 0.00 & -- & -- & 0.00 & -- & -- \\
PURA & 0.00 & -- & -- & 0.00 & -- & -- & 0.00 & -- & -- & 0.00 & -- & -- \\
RSBH & 0.00 & -- & -- & 0.00 & -- & -- & 0.00 & -- & -- & 0.00 & -- & -- \\
WaterMod & 0.00 & -- & -- & 0.00 & -- & -- & 0.00 & -- & -- & 0.00 & -- & -- \\
MC$^2$Mark & 0.80 & -- & -- & 0.00 & -- & -- & 0.00 & -- & -- & 0.20 & -- & -- \\
\midrule
BiMark & 1.60 & 99.48 & 95.80 & 0.00 & 81.24 & 22.60 & 0.00 & 65.98 & 6.40 & 0.00 & 91.68 & 57.00 \\
MOSAIC & 0.00 & 50.17 & 1.00 & 0.00 & 50.07 & 0.80 & 0.00 & 50.07 & 0.80 & 0.00 & 50.27 & 1.20 \\
MPAC & 1.60 & 97.40 & 79.40 & 0.00 & 76.88 & 17.60 & 0.00 & 62.46 & 7.00 & 0.00 & 84.68 & 36.00 \\
QuantileMark & 0.00 & 48.73 & 1.60 & 0.00 & 50.21 & 1.20 & 0.00 & 50.96 & 1.60 & 0.00 & 50.16 & 0.40 \\
StealthInk & 0.00 & 78.50 & 12.60 & 0.00 & 53.15 & 1.40 & 0.00 & 52.42 & 0.60 & 0.00 & 62.42 & 3.20 \\
WeaveMark & 26.80 & 98.75 & 84.00 & 0.20 & 80.34 & 18.60 & 0.20 & 67.43 & 7.00 & 3.60 & 93.07 & 47.80 \\
XMark & 0.20 & 85.53 & 27.60 & 0.00 & 58.00 & 2.80 & 0.00 & 55.64 & 2.20 & 0.00 & 66.58 & 6.20 \\
MirrorMark & 0.00 & 76.99 & 11.60 & 0.00 & 56.70 & 1.60 & 0.00 & 53.81 & 1.20 & 0.00 & 66.10 & 3.20 \\
EBEW & 10.20 & 96.51 & 81.40 & 0.00 & 57.63 & 2.80 & 0.00 & 53.17 & 1.80 & 1.20 & 78.47 & 26.00 \\
ClockMark & 85.00 & \textbf{99.75} & \textbf{98.20} & 7.00 & \textbf{92.10} & \textbf{53.20} & 1.00 & \textbf{75.41} & \textbf{16.20} & 35.40 & \textbf{96.44} & 75.40 \\
\midrule
\method{} & \textbf{97.60} & 99.58 & \textbf{98.20} & \textbf{45.20} & 84.69 & 50.80 & \textbf{7.20} & 61.26 & 8.60 & \textbf{72.60} & 92.89 & \textbf{76.80} \\
\bottomrule
\end{tabular*}
\caption{Robustness to editing on LFQA with Gemma 2 9B Base and 32-bit messages. Exact-message recovery rate (EMR), area under the ROC curve (AUC), and true positive rate (TPR) at a target false positive rate (FPR) of 1\% are percentages. Bold marks the best EMR, AUC, and TPR before rounding. Dashes indicate unavailable or inapplicable results.}
\label{tab:robust-gemma_base-LFQA}
\end{table*}

\begin{table*}[p]
\captionsetup{skip=6pt}
\renewcommand{\arraystretch}{0.89}
\centering\fontsize{8}{9.3}\selectfont
\def\settingtablebody{
\toprule
\multicolumn{1}{@{}c}{\multirow[c]{2}{*}[-\dimexpr(\aboverulesep+\belowrulesep+\cmidrulewidth)/2\relax]{Method}} & \multicolumn{4}{c}{\textbf{32 bits}} & \multicolumn{4}{c}{\textbf{64 bits}} \\
\cmidrule(lr){2-5}\cmidrule(lr){6-9}
 & PPL$\downarrow$ & EMR$\uparrow$ & AUC$\uparrow$ & TPR$\uparrow$ & PPL$\downarrow$ & EMR$\uparrow$ & AUC$\uparrow$ & TPR$\uparrow$ \\
\midrule
NoWM & 13.03 & -- & -- & -- & 13.03 & -- & -- & -- \\
\midrule
BalanceMarking & 13.45 & 20.60 & -- & -- & 13.51 & 0.00 & -- & -- \\
CredID & 14.31 & 17.20 & -- & -- & 14.32 & 0.00 & -- & -- \\
PURA & 13.15 & 92.80 & -- & -- & 13.03 & 30.00 & -- & -- \\
RSBH & 13.98 & 0.00 & -- & -- & 13.76 & 0.00 & -- & -- \\
WaterMod & 21.04 & 9.00 & -- & -- & 20.64 & 0.00 & -- & -- \\
MC$^2$Mark & 12.74 & 69.60 & -- & -- & 12.67 & 10.40 & -- & -- \\
\midrule
BiMark & 12.76 & 26.80 & 99.54 & 99.00 & 13.19 & 0.00 & 99.73 & 99.00 \\
MOSAIC & 15.31 & 9.20 & 55.82 & 12.20 & 15.31 & 0.00 & 50.07 & 0.20 \\
MPAC & 17.67 & 10.20 & 99.59 & 98.60 & 17.51 & 0.00 & 99.36 & 96.40 \\
QuantileMark & 12.93 & 45.80 & 99.64 & 99.00 & 13.24 & 1.20 & 99.65 & 97.40 \\
StealthInk & 13.37 & 2.60 & 98.83 & 89.20 & 13.40 & 0.00 & 97.15 & 80.40 \\
WeaveMark & 13.00 & 95.20 & 99.82 & 99.00 & 13.15 & 27.40 & \textbf{99.97} & \textbf{99.60} \\
XMark & 16.24 & 8.20 & 98.96 & 92.00 & 16.99 & 0.00 & 97.48 & 78.00 \\
MirrorMark & 13.25 & 17.60 & 99.79 & 99.40 & 12.93 & 0.00 & 99.46 & 97.80 \\
EBEW & 13.50 & 98.00 & 99.89 & 99.40 & 13.49 & 80.40 & 99.65 & 99.00 \\
ClockMark & 13.32 & 99.20 & 99.84 & 99.40 & 13.22 & 80.00 & 99.84 & 99.40 \\
\midrule
\method{} & 13.10 & \textbf{99.40} & \textbf{99.96} & \textbf{99.80} & 12.98 & \textbf{97.20} & 99.55 & 98.60 \\
\bottomrule
}
\setlength{\tabcolsep}{0pt}
\sbox{0}{\begin{tabular}{@{}lrrrrrrrr@{}}\settingtablebody\end{tabular}}
\setlength{\tabcolsep}{\dimexpr(\textwidth-\wd0)/16\relax}
\begin{tabular}{@{}lrrrrrrrr@{}}\settingtablebody\end{tabular}
\caption{Unedited text from Llama 3 8B Base on C4. PPL denotes mean perplexity. NoWM is the unwatermarked baseline. Exact-message recovery rate (EMR), area under the ROC curve (AUC), and true positive rate (TPR) at a target false positive rate (FPR) of 1\% are percentages. Bold marks the best EMR, AUC, and TPR before rounding. Dashes indicate unavailable or inapplicable results.}
\label{tab:full-llama_base-C4}
\end{table*}

\begin{table*}[p]
\captionsetup{skip=6pt}
\renewcommand{\arraystretch}{0.89}
\centering\fontsize{8}{9.3}\selectfont
\setlength{\tabcolsep}{1pt}
\begin{tabular*}{\linewidth}{@{\extracolsep{\fill}}lrrrrrrrrr@{}}
\toprule
\multicolumn{1}{@{}c}{\multirow[c]{2}{*}[-\dimexpr(\aboverulesep+\belowrulesep+\cmidrulewidth)/2\relax]{Method}} & \multicolumn{3}{c}{\textbf{Deletion 10\%}} & \multicolumn{3}{c}{\textbf{Deletion 30\%}} & \multicolumn{3}{c}{\textbf{Deletion 50\%}} \\
\cmidrule(lr){2-4}\cmidrule(lr){5-7}\cmidrule(lr){8-10}
 & EMR$\uparrow$ & AUC$\uparrow$ & TPR$\uparrow$ & EMR$\uparrow$ & AUC$\uparrow$ & TPR$\uparrow$ & EMR$\uparrow$ & AUC$\uparrow$ & TPR$\uparrow$ \\
\midrule
BalanceMarking & 0.00 & -- & -- & 0.00 & -- & -- & 0.00 & -- & -- \\
CredID & 0.60 & -- & -- & 0.00 & -- & -- & 0.00 & -- & -- \\
PURA & 37.00 & -- & -- & 0.20 & -- & -- & 0.00 & -- & -- \\
RSBH & 0.00 & -- & -- & 0.00 & -- & -- & 0.00 & -- & -- \\
WaterMod & 0.00 & -- & -- & 0.00 & -- & -- & 0.00 & -- & -- \\
MC$^2$Mark & 14.40 & -- & -- & 0.00 & -- & -- & 0.00 & -- & -- \\
\midrule
BiMark & 4.60 & 99.55 & 99.00 & 0.00 & 97.39 & 80.20 & 0.00 & 74.13 & 13.00 \\
MOSAIC & 0.40 & 50.09 & 0.80 & 0.00 & 49.89 & 0.40 & 0.00 & 49.89 & 0.40 \\
MPAC & 5.20 & 99.49 & 96.20 & 0.40 & 95.93 & 71.20 & 0.00 & 81.44 & 20.40 \\
QuantileMark & 1.40 & 96.31 & 68.40 & 0.00 & 54.74 & 1.20 & 0.00 & 47.69 & 0.60 \\
StealthInk & 0.00 & 92.62 & 41.60 & 0.00 & 57.70 & 1.60 & 0.00 & 46.41 & 1.00 \\
WeaveMark & 67.80 & 99.63 & 96.80 & 1.80 & 95.55 & 52.20 & 0.00 & 75.46 & 11.00 \\
XMark & 1.20 & 94.29 & 54.00 & 0.00 & 70.58 & 6.60 & 0.00 & 55.20 & 1.80 \\
MirrorMark & 0.00 & 90.87 & 34.60 & 0.00 & 65.20 & 4.00 & 0.00 & 54.22 & 2.00 \\
EBEW & 58.80 & 99.45 & 97.80 & 0.20 & 74.91 & 18.00 & 0.00 & 51.67 & 1.20 \\
ClockMark & 98.40 & \textbf{99.88} & 99.40 & 72.60 & \textbf{99.77} & \textbf{96.60} & 6.60 & \textbf{93.06} & \textbf{52.20} \\
\midrule
\method{} & \textbf{99.40} & 99.87 & \textbf{99.80} & \textbf{95.20} & 99.22 & 95.80 & \textbf{34.80} & 81.99 & 40.40 \\
\bottomrule
\end{tabular*}

\par\medskip

\centering\fontsize{8}{9.3}\selectfont
\setlength{\tabcolsep}{1pt}
\begin{tabular*}{\linewidth}{@{\extracolsep{\fill}}lrrrrrrrrrrrr@{}}
\toprule
\multicolumn{1}{@{}c}{\multirow[c]{2}{*}[-\dimexpr(\aboverulesep+\belowrulesep+\cmidrulewidth)/2\relax]{Method}} & \multicolumn{3}{c}{\textbf{Substitution 10\%}} & \multicolumn{3}{c}{\textbf{Substitution 30\%}} & \multicolumn{3}{c}{\textbf{Substitution 50\%}} & \multicolumn{3}{c}{\textbf{Paraphrasing}} \\
\cmidrule(lr){2-4}\cmidrule(lr){5-7}\cmidrule(lr){8-10}\cmidrule(lr){11-13}
 & EMR$\uparrow$ & AUC$\uparrow$ & TPR$\uparrow$ & EMR$\uparrow$ & AUC$\uparrow$ & TPR$\uparrow$ & EMR$\uparrow$ & AUC$\uparrow$ & TPR$\uparrow$ & EMR$\uparrow$ & AUC$\uparrow$ & TPR$\uparrow$ \\
\midrule
BalanceMarking & 0.20 & -- & -- & 0.00 & -- & -- & 0.00 & -- & -- & 0.00 & -- & -- \\
CredID & 0.40 & -- & -- & 0.00 & -- & -- & 0.00 & -- & -- & 0.00 & -- & -- \\
PURA & 5.60 & -- & -- & 0.00 & -- & -- & 0.00 & -- & -- & 0.60 & -- & -- \\
RSBH & 0.00 & -- & -- & 0.00 & -- & -- & 0.00 & -- & -- & 0.00 & -- & -- \\
WaterMod & 0.00 & -- & -- & 0.00 & -- & -- & 0.00 & -- & -- & 0.00 & -- & -- \\
MC$^2$Mark & 2.40 & -- & -- & 0.00 & -- & -- & 0.00 & -- & -- & 0.00 & -- & -- \\
\midrule
BiMark & 0.00 & 99.31 & 96.60 & 0.00 & 87.54 & 33.20 & 0.00 & 63.22 & 4.80 & 0.00 & 90.43 & 53.60 \\
MOSAIC & 0.00 & 50.09 & 0.80 & 0.00 & 49.79 & 0.20 & 0.00 & 49.89 & 0.40 & 0.00 & 49.89 & 0.40 \\
MPAC & 1.00 & 97.30 & 81.60 & 0.00 & 80.22 & 19.80 & 0.00 & 58.40 & 2.80 & 0.00 & 80.92 & 28.00 \\
QuantileMark & 0.00 & 85.05 & 29.40 & 0.00 & 54.10 & 1.20 & 0.00 & 49.28 & 1.00 & 0.00 & 62.28 & 6.00 \\
StealthInk & 0.00 & 80.89 & 15.00 & 0.00 & 54.74 & 1.60 & 0.00 & 51.71 & 0.40 & 0.00 & 58.50 & 1.80 \\
WeaveMark & 25.60 & 98.64 & 83.00 & 0.00 & 85.93 & 19.80 & 0.00 & 65.44 & 4.40 & 1.60 & 90.31 & 35.60 \\
XMark & 0.00 & 85.03 & 21.60 & 0.00 & 57.34 & 2.80 & 0.00 & 50.48 & 0.40 & 0.00 & 63.26 & 4.00 \\
MirrorMark & 0.00 & 79.14 & 12.20 & 0.00 & 56.71 & 2.00 & 0.00 & 53.24 & 1.00 & 0.00 & 66.19 & 4.60 \\
EBEW & 10.40 & 98.29 & 85.40 & 0.00 & 59.73 & 5.00 & 0.00 & 50.47 & 1.20 & 0.40 & 76.61 & 22.00 \\
ClockMark & 89.20 & 99.58 & \textbf{98.60} & 12.20 & \textbf{94.52} & \textbf{66.20} & 0.40 & \textbf{71.17} & \textbf{9.20} & 28.60 & \textbf{95.37} & \textbf{70.40} \\
\midrule
\method{} & \textbf{98.20} & \textbf{99.77} & \textbf{98.60} & \textbf{57.40} & 88.63 & 60.20 & \textbf{3.40} & 55.50 & 4.00 & \textbf{61.60} & 87.45 & 63.40 \\
\bottomrule
\end{tabular*}
\caption{Robustness to editing on C4 with Llama 3 8B Base and 32-bit messages. Exact-message recovery rate (EMR), area under the ROC curve (AUC), and true positive rate (TPR) at a target false positive rate (FPR) of 1\% are percentages. Bold marks the best EMR, AUC, and TPR before rounding. Dashes indicate unavailable or inapplicable results.}
\label{tab:robust-llama_base-C4}
\end{table*}

\begin{table*}[p]
\captionsetup{skip=6pt}
\renewcommand{\arraystretch}{0.89}
\centering\fontsize{8}{9.3}\selectfont
\def\settingtablebody{
\toprule
\multicolumn{1}{@{}c}{\multirow[c]{2}{*}[-\dimexpr(\aboverulesep+\belowrulesep+\cmidrulewidth)/2\relax]{Method}} & \multicolumn{4}{c}{\textbf{32 bits}} & \multicolumn{4}{c}{\textbf{64 bits}} \\
\cmidrule(lr){2-5}\cmidrule(lr){6-9}
 & PPL$\downarrow$ & EMR$\uparrow$ & AUC$\uparrow$ & TPR$\uparrow$ & PPL$\downarrow$ & EMR$\uparrow$ & AUC$\uparrow$ & TPR$\uparrow$ \\
\midrule
NoWM & 13.62 & -- & -- & -- & 13.62 & -- & -- & -- \\
\midrule
BalanceMarking & 13.86 & 21.40 & -- & -- & 14.43 & 0.00 & -- & -- \\
CredID & 16.00 & 20.80 & -- & -- & 15.94 & 0.00 & -- & -- \\
PURA & 14.16 & 91.60 & -- & -- & 13.89 & 38.20 & -- & -- \\
RSBH & 15.58 & 0.20 & -- & -- & 15.61 & 0.00 & -- & -- \\
WaterMod & 25.24 & 23.60 & -- & -- & 24.42 & 0.20 & -- & -- \\
MC$^2$Mark & 12.49 & 68.40 & -- & -- & 12.68 & 13.60 & -- & -- \\
\midrule
BiMark & 13.76 & 35.80 & 99.87 & \textbf{99.60} & 13.87 & 0.00 & \textbf{99.99} & \textbf{99.80} \\
MOSAIC & 16.91 & 11.20 & 57.72 & 14.80 & 17.04 & 0.00 & 50.17 & 0.80 \\
MPAC & 18.92 & 14.60 & 99.38 & 96.40 & 19.57 & 0.00 & 98.91 & 95.20 \\
QuantileMark & 13.71 & 57.00 & 99.86 & 98.20 & 14.08 & 2.00 & 99.66 & 98.00 \\
StealthInk & 13.64 & 3.60 & 98.80 & 90.00 & 13.93 & 0.00 & 97.34 & 82.40 \\
WeaveMark & 13.89 & 93.80 & \textbf{99.87} & 99.20 & 13.83 & 38.40 & 99.91 & 98.20 \\
XMark & 18.36 & 8.40 & 98.24 & 90.80 & 18.50 & 0.00 & 97.36 & 78.60 \\
MirrorMark & 14.27 & 23.80 & 99.83 & 99.20 & 13.71 & 0.20 & 99.77 & 96.80 \\
EBEW & 13.62 & 92.60 & 99.67 & 98.60 & 13.01 & 76.20 & 99.71 & 98.20 \\
ClockMark & 13.85 & 98.60 & 99.84 & \textbf{99.60} & 14.11 & 84.40 & 99.92 & 99.40 \\
\midrule
\method{} & 13.95 & \textbf{99.60} & 99.85 & \textbf{99.60} & 13.87 & \textbf{97.20} & 99.35 & 98.40 \\
\bottomrule
}
\setlength{\tabcolsep}{0pt}
\sbox{0}{\begin{tabular}{@{}lrrrrrrrr@{}}\settingtablebody\end{tabular}}
\setlength{\tabcolsep}{\dimexpr(\textwidth-\wd0)/16\relax}
\begin{tabular}{@{}lrrrrrrrr@{}}\settingtablebody\end{tabular}
\caption{Unedited text from Llama 3 8B Base on LFQA. PPL denotes mean perplexity. NoWM is the unwatermarked baseline. Exact-message recovery rate (EMR), area under the ROC curve (AUC), and true positive rate (TPR) at a target false positive rate (FPR) of 1\% are percentages. Bold marks the best EMR, AUC, and TPR before rounding. Dashes indicate unavailable or inapplicable results.}
\label{tab:full-llama_base-LFQA}
\end{table*}

\begin{table*}[p]
\captionsetup{skip=6pt}
\renewcommand{\arraystretch}{0.89}
\centering\fontsize{8}{9.3}\selectfont
\setlength{\tabcolsep}{1pt}
\begin{tabular*}{\linewidth}{@{\extracolsep{\fill}}lrrrrrrrrr@{}}
\toprule
\multicolumn{1}{@{}c}{\multirow[c]{2}{*}[-\dimexpr(\aboverulesep+\belowrulesep+\cmidrulewidth)/2\relax]{Method}} & \multicolumn{3}{c}{\textbf{Deletion 10\%}} & \multicolumn{3}{c}{\textbf{Deletion 30\%}} & \multicolumn{3}{c}{\textbf{Deletion 50\%}} \\
\cmidrule(lr){2-4}\cmidrule(lr){5-7}\cmidrule(lr){8-10}
 & EMR$\uparrow$ & AUC$\uparrow$ & TPR$\uparrow$ & EMR$\uparrow$ & AUC$\uparrow$ & TPR$\uparrow$ & EMR$\uparrow$ & AUC$\uparrow$ & TPR$\uparrow$ \\
\midrule
BalanceMarking & 0.60 & -- & -- & 0.00 & -- & -- & 0.00 & -- & -- \\
CredID & 1.00 & -- & -- & 0.00 & -- & -- & 0.00 & -- & -- \\
PURA & 44.80 & -- & -- & 0.00 & -- & -- & 0.00 & -- & -- \\
RSBH & 0.00 & -- & -- & 0.00 & -- & -- & 0.00 & -- & -- \\
WaterMod & 0.00 & -- & -- & 0.00 & -- & -- & 0.00 & -- & -- \\
MC$^2$Mark & 19.20 & -- & -- & 0.00 & -- & -- & 0.00 & -- & -- \\
\midrule
BiMark & 6.40 & \textbf{99.92} & \textbf{99.20} & 0.00 & 98.15 & 83.60 & 0.00 & 77.53 & 19.40 \\
MOSAIC & 0.60 & 50.56 & 1.80 & 0.00 & 49.46 & 0.20 & 0.00 & 49.36 & 0.00 \\
MPAC & 5.80 & 98.99 & 94.80 & 0.80 & 96.17 & 70.00 & 0.00 & 83.39 & 16.40 \\
QuantileMark & 4.00 & 95.45 & 72.80 & 0.00 & 57.15 & 1.20 & 0.00 & 49.01 & 0.40 \\
StealthInk & 0.00 & 92.88 & 52.80 & 0.00 & 60.32 & 4.40 & 0.00 & 47.14 & 0.60 \\
WeaveMark & 75.20 & 99.65 & 96.60 & 2.40 & 95.41 & 60.40 & 0.00 & 78.34 & 14.00 \\
XMark & 1.00 & 95.73 & 60.00 & 0.00 & 71.80 & 5.60 & 0.00 & 51.45 & 1.20 \\
MirrorMark & 0.00 & 90.79 & 36.60 & 0.00 & 65.16 & 3.40 & 0.00 & 50.54 & 0.60 \\
EBEW & 64.20 & 98.98 & 96.20 & 0.00 & 79.76 & 22.20 & 0.00 & 51.39 & 0.80 \\
ClockMark & 97.20 & 99.69 & \textbf{99.20} & 74.80 & \textbf{99.26} & \textbf{97.20} & 10.20 & \textbf{94.11} & \textbf{55.80} \\
\midrule
\method{} & \textbf{98.60} & 99.45 & 98.80 & \textbf{94.40} & 98.99 & 96.80 & \textbf{48.00} & 85.70 & 51.80 \\
\bottomrule
\end{tabular*}

\par\medskip

\centering\fontsize{8}{9.3}\selectfont
\setlength{\tabcolsep}{1pt}
\begin{tabular*}{\linewidth}{@{\extracolsep{\fill}}lrrrrrrrrrrrr@{}}
\toprule
\multicolumn{1}{@{}c}{\multirow[c]{2}{*}[-\dimexpr(\aboverulesep+\belowrulesep+\cmidrulewidth)/2\relax]{Method}} & \multicolumn{3}{c}{\textbf{Substitution 10\%}} & \multicolumn{3}{c}{\textbf{Substitution 30\%}} & \multicolumn{3}{c}{\textbf{Substitution 50\%}} & \multicolumn{3}{c}{\textbf{Paraphrasing}} \\
\cmidrule(lr){2-4}\cmidrule(lr){5-7}\cmidrule(lr){8-10}\cmidrule(lr){11-13}
 & EMR$\uparrow$ & AUC$\uparrow$ & TPR$\uparrow$ & EMR$\uparrow$ & AUC$\uparrow$ & TPR$\uparrow$ & EMR$\uparrow$ & AUC$\uparrow$ & TPR$\uparrow$ & EMR$\uparrow$ & AUC$\uparrow$ & TPR$\uparrow$ \\
\midrule
BalanceMarking & 0.20 & -- & -- & 0.00 & -- & -- & 0.00 & -- & -- & 0.00 & -- & -- \\
CredID & 0.60 & -- & -- & 0.00 & -- & -- & 0.00 & -- & -- & 0.00 & -- & -- \\
PURA & 10.40 & -- & -- & 0.20 & -- & -- & 0.20 & -- & -- & 1.00 & -- & -- \\
RSBH & 0.00 & -- & -- & 0.00 & -- & -- & 0.00 & -- & -- & 0.00 & -- & -- \\
WaterMod & 0.00 & -- & -- & 0.00 & -- & -- & 0.00 & -- & -- & 0.00 & -- & -- \\
MC$^2$Mark & 1.20 & -- & -- & 0.00 & -- & -- & 0.00 & -- & -- & 0.20 & -- & -- \\
\midrule
BiMark & 0.60 & 99.16 & 94.80 & 0.00 & 85.87 & 33.60 & 0.00 & 66.16 & 9.00 & 0.00 & 93.47 & 63.20 \\
MOSAIC & 0.00 & 49.65 & 0.40 & 0.00 & 49.66 & 0.60 & 0.00 & 49.66 & 0.60 & 0.00 & 49.86 & 0.80 \\
MPAC & 2.40 & 96.60 & 81.00 & 0.00 & 80.93 & 20.40 & 0.00 & 62.79 & 3.80 & 0.00 & 84.73 & 30.20 \\
QuantileMark & 0.40 & 85.58 & 33.40 & 0.00 & 52.18 & 1.60 & 0.00 & 51.42 & 1.40 & 0.20 & 66.62 & 6.00 \\
StealthInk & 0.00 & 79.21 & 17.60 & 0.00 & 53.57 & 3.40 & 0.00 & 52.29 & 2.40 & 0.00 & 61.15 & 4.60 \\
WeaveMark & 30.80 & 98.48 & 84.40 & 0.20 & 84.25 & 22.60 & 0.00 & 68.46 & 6.20 & 2.40 & 92.06 & 47.40 \\
XMark & 0.20 & 85.62 & 27.20 & 0.00 & 57.95 & 2.00 & 0.00 & 52.66 & 1.20 & 0.00 & 67.03 & 6.40 \\
MirrorMark & 0.00 & 77.96 & 15.00 & 0.00 & 55.12 & 1.60 & 0.00 & 51.91 & 1.20 & 0.00 & 64.37 & 4.40 \\
EBEW & 12.00 & 96.07 & 81.40 & 0.00 & 61.77 & 5.00 & 0.00 & 53.67 & 2.40 & 1.00 & 76.85 & 24.00 \\
ClockMark & 88.00 & \textbf{99.55} & \textbf{97.60} & 15.20 & \textbf{94.71} & \textbf{62.00} & 1.20 & \textbf{76.11} & \textbf{16.20} & 34.00 & \textbf{95.32} & 73.60 \\
\midrule
\method{} & \textbf{95.00} & 98.62 & 95.60 & \textbf{58.00} & 87.12 & 61.20 & \textbf{9.00} & 62.94 & 11.60 & \textbf{70.40} & 91.61 & \textbf{74.40} \\
\bottomrule
\end{tabular*}
\caption{Robustness to editing on LFQA with Llama 3 8B Base and 32-bit messages. Exact-message recovery rate (EMR), area under the ROC curve (AUC), and true positive rate (TPR) at a target false positive rate (FPR) of 1\% are percentages. Bold marks the best EMR, AUC, and TPR before rounding. Dashes indicate unavailable or inapplicable results.}
\label{tab:robust-llama_base-LFQA}
\end{table*}

\endgroup

\setlength{\intextsep}{8pt plus 2pt minus 1pt}

\twocolumn[{
\begin{minipage}{\textwidth}
\setlength{\intextsep}{8pt}
\setlength{\aboverulesep}{1.7pt}
\setlength{\belowrulesep}{1.7pt}
\begin{table}[H]
\captionsetup{skip=3pt}
\centering\normalsize
\renewcommand{\arraystretch}{1.2}
\setlength{\tabcolsep}{2pt}
\begin{tabular*}{\linewidth}{@{\extracolsep{\fill}}ll*{8}{r}@{}}
\toprule
\multirow{2}{*}[-\dimexpr(\aboverulesep+\belowrulesep+\cmidrulewidth)/2\relax]{Model} & \multirow{2}{*}[-\dimexpr(\aboverulesep+\belowrulesep+\cmidrulewidth)/2\relax]{Dataset} & \multicolumn{4}{c}{\textbf{32 bits}} & \multicolumn{4}{c}{\textbf{64 bits}} \\
\cmidrule(lr){3-6}\cmidrule(lr){7-10}
& & 0.1\% & 0.5\% & 1\% & 5\% & 0.1\% & 0.5\% & 1\% & 5\% \\
\midrule
\multirow{2}{*}{Gemma 2 9B Base} & C4 & 0.02 & 0.24 & 0.46 & 2.84 & 0.04 & 0.06 & 0.14 & 0.74 \\
 & LFQA & 0.06 & 0.22 & 0.60 & 2.74 & 0.04 & 0.14 & 0.24 & 0.80 \\
\midrule
\multirow{2}{*}{Llama 3 8B Base} & C4 & 0.10 & 0.44 & 0.82 & 2.98 & 0.04 & 0.08 & 0.16 & 0.78 \\
 & LFQA & 0.06 & 0.28 & 0.54 & 2.52 & 0.02 & 0.04 & 0.16 & 0.66 \\
\bottomrule
\end{tabular*}
\caption{Observed FPR (\%) of \method{} at four levels $\alpha$. Unwatermarked texts serve only to measure FPR.}
\label{tab:calibration}
\end{table}

\begin{table}[H]
\captionsetup{skip=3pt}
\centering\normalsize
\renewcommand{\arraystretch}{1.2}
\setlength{\tabcolsep}{2pt}
\begin{tabular*}{\linewidth}{@{\extracolsep{\fill}}l*{8}{r}@{}}
\toprule
& \multicolumn{2}{c}{\textbf{Gemma 2 on C4}} & \multicolumn{2}{c}{\textbf{Gemma 2 on LFQA}} & \multicolumn{2}{c}{\textbf{Llama 3 on C4}} & \multicolumn{2}{c}{\textbf{Llama 3 on LFQA}} \\
\cmidrule(lr){2-3}\cmidrule(lr){4-5}\cmidrule(lr){6-7}\cmidrule(lr){8-9}
Setting & Emp. & Theo. & Emp. & Theo. & Emp. & Theo. & Emp. & Theo. \\
\midrule
Clean (32 bits) & 100.00 & 100.00 & 99.60 & 99.60 & 99.80 & 99.80 & 99.60 & 99.40 \\
Clean (64 bits) & 100.00 & 99.40 & 99.20 & 99.20 & 98.60 & 98.60 & 98.40 & 98.40 \\
\addlinespace[1.4pt]
Random deletion 10\% & 99.80 & 99.80 & 99.40 & 99.40 & 99.80 & 99.80 & 98.80 & 98.80 \\
Random deletion 30\% & 96.40 & 96.20 & 96.80 & 96.80 & 95.80 & 95.40 & 96.80 & 96.40 \\
Random deletion 50\% & 37.20 & 34.00 & 46.20 & 43.00 & 40.40 & 39.40 & 51.80 & 49.60 \\
\addlinespace[1.4pt]
Substitution 10\% & 98.80 & 98.80 & 98.20 & 98.20 & 98.60 & 98.60 & 95.60 & 95.20 \\
Substitution 30\% & 40.00 & 39.00 & 50.80 & 48.00 & 60.20 & 58.80 & 61.20 & 58.00 \\
Substitution 50\% & 3.00 & 2.60 & 8.60 & 8.20 & 4.00 & 3.80 & 11.60 & 10.40 \\
\addlinespace[1.4pt]
Paraphrasing & 68.20 & 65.60 & 76.80 & 76.20 & 63.40 & 63.40 & 74.40 & 72.80 \\
\bottomrule
\end{tabular*}
\caption{True positive rate (TPR, \%) of \method{} using the empirical thresholds (Emp.) from the ROC analysis or the theoretical test (Theo., $\alpha=1\%$) on the same texts. All edits apply to 32-bit messages.}
\label{tab:detection-power}
\end{table}
\end{minipage}
\par\vspace{\baselineskip}
}]
\section{Detection without Empirical Calibration}
\label{app:analysis}
\textbf{False positive rate.} After message selection, we declare a watermark if $p_{\mathrm{det}}\leq\alpha$ (Section~\ref{sec:detection}). All 32 observed false positive rates (FPRs) are at or below $\alpha$ (Table~\ref{tab:calibration}), consistent with Theorem~\ref{thm:fpr}.

\newpage
\noindent\textbf{Detection power.} At $\alpha=1\%$, FPR falls from 0.98\% under empirical calibration to 0.14--0.82\%. TPR drops by at most 0.60 percentage points on clean text and 3.20 points after editing (Table~\ref{tab:detection-power}).

\end{document}